\documentclass[journal]{IEEEtran}

\usepackage{amsmath,amsfonts,amssymb}
\usepackage{array}
\usepackage{booktabs}
\usepackage{graphicx}
\usepackage{cite}
\usepackage[hyphens]{url}
\usepackage{xcolor}
\usepackage{xspace}
\usepackage{tabularx}
\usepackage{multirow}
\usepackage{afterpage}
\usepackage{placeins}
\usepackage{stfloats}
\usepackage{textcomp}
\usepackage[caption=false,font=footnotesize,labelfont=sf,textfont=sf]{subfig}

\definecolor{FACTTableGreen}{RGB}{0,105,55}
\definecolor{FACTTableFill}{RGB}{204,247,198}

\newcommand{\bodyfigcaption}[2]{%
  \refstepcounter{figure}%
  \par\noindent\parbox{\linewidth}{\normalfont\normalsize Fig.~\thefigure. #1\label{#2}}%
}

\begin{document}

\title{FACT: High-throughput Constrained Decoding for Agent Function Call Serving via GPU Acceleration}

\author{Ziheng Qin, Jiuchen Shi,~\IEEEmembership{Member,~IEEE}, Zhiyuan Hu, Yuhui Li, and Jiannong Cao,~\IEEEmembership{Fellow,~IEEE}%
\thanks{Ziheng Qin, Jiuchen Shi, Zhiyuan Hu, Yuhui Li, and Jiannong Cao are with the Department of Computing, The Hong Kong Polytechnic University, Hong Kong SAR, China (e-mail: zi-heng.qin@connect.polyu.hk; jiuchen.shi@polyu.edu.hk; zhi-yuan.hu@connect.polyu.hk; merrill.li@connect.polyu.hk; jiannong.cao@polyu.edu.hk). Jiuchen Shi is the corresponding author.}}

\markboth{IEEE Transactions on Parallel and Distributed Systems}%
{FACT: High-throughput Constrained Decoding for Agent Function Call Serving via GPU Acceleration}

\maketitle

\begin{abstract}
In modern LLM serving systems, strict mode for agent function calls relies on constrained decoding to guarantee schema-valid tool invocations. 
However, existing constrained decoding backends suffer from low throughput in practical serving systems. 
A major reason is that constraint enforcement is performed through CPU-centric symbolic execution or per-request grammar processing, which forces the GPU to wait after each decode step, creating a GPU bubble.
% , data movement, and other types of overheads. 
This situation becomes more severe under large-batch multi-schema workloads, where different requests may follow different function-call schemas.

We therefore present \textbf{FACT}, a \textbf{F}unction-call \textbf{A}gent \textbf{C}onstrained decoding system with \textbf{T}hroughput-oriented GPU acceleration. 
FACT is based on the observation that practical function-call schemas are bounded and highly regular, so they can be
represented as tokenizer-aware Deterministic Finite Automata (DFAs) and enforced through parallel GPU table lookups.
FACT combines a \textit{Compact Schema Builder}, which precompiles schemas into compact GPU-resident DFA tables, with a \textit{GPU Batch Constraint Executor}, which batches valid-token masking and DFA-state updates on the GPU.
Under large-batch multi-schema function-calling workloads, evaluation results show that FACT increases Tokens Per Second (TPS) by 2.02$\times$ on average,
% \textbf{4.26$\times$} lower P95 latency, \textbf{2.20$\times$} lower cold-schema serving latency, and \textbf{100\%} schema validity
compared to prior state-of-the-art constrained-decoding backends.
FACT also preserves 100.00\% schema-valid outputs in the end-to-end function-call accuracy evaluation.
\end{abstract}

\begin{IEEEkeywords}
LLM serving, constrained decoding, GPU batch processing, parallel inference systems.
\end{IEEEkeywords}

\section{Introduction}
\begin{figure}[!t]
    \centering
    \includegraphics[width=0.98\linewidth]{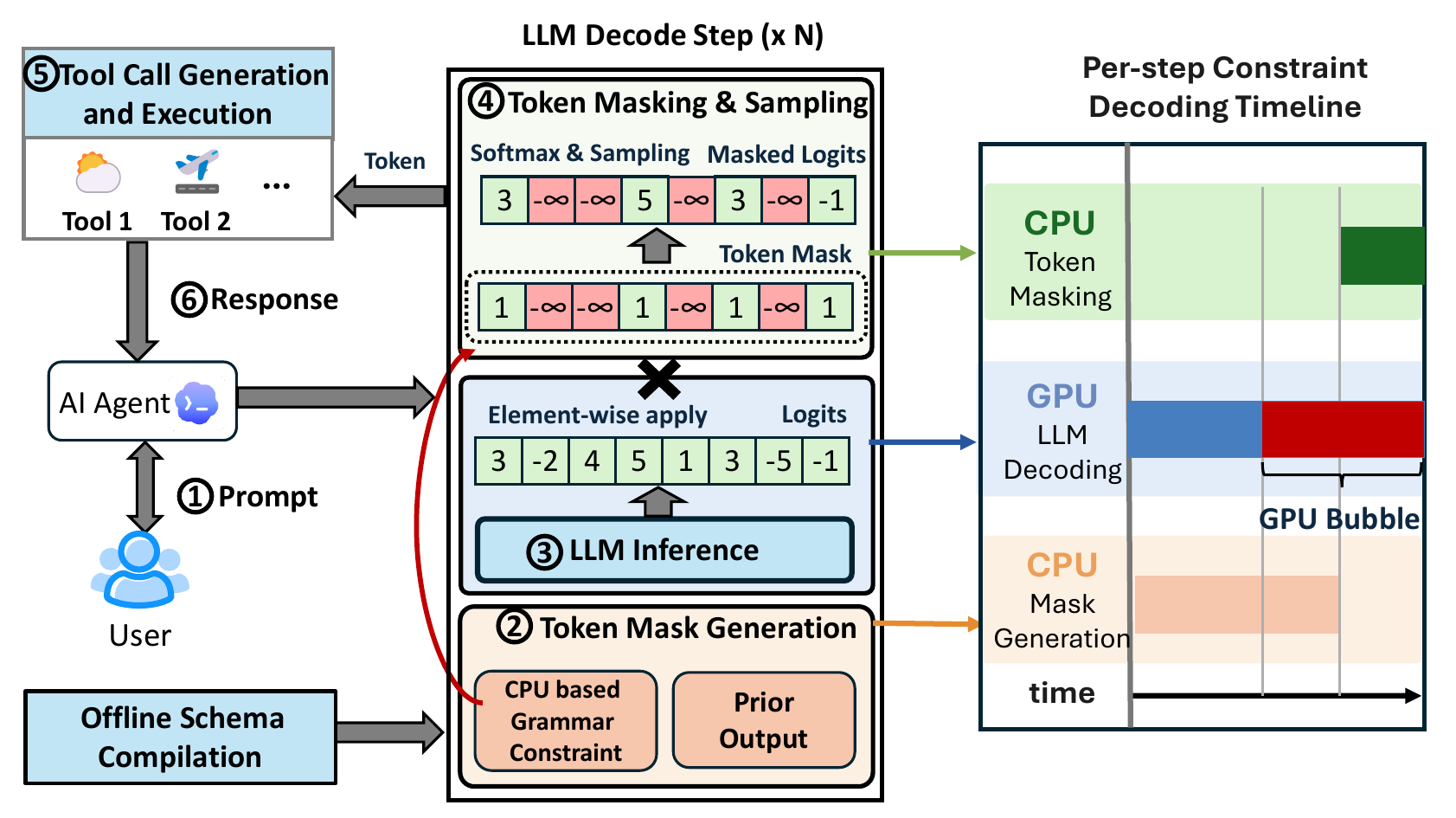}
    \bodyfigcaption{
    The execution workflow of constrained decoding in agent function call serving.
    The left part shows the user prompt, the offline compiled schemas, and the tool call generation and execution.
    The middle part shows token-by-token decoding with schema constraints.
    The right part highlights the CPU-side constraint computation that can create GPU bubbles in existing backends.
    }{fig:constraint-decoding-agent}
    \vspace{-0.7em}
\end{figure}

Large language models (LLMs) have rapidly evolved from passive text generators into increasingly capable decision-making agents~\cite{yao2022react,toolformer,reflexion,wang2024survey}.
By combining reasoning, tool use, and external feedback, LLM-based agents can turn a user request into concrete actions over software systems.
Among these capabilities, \emph{function calling} has become an important interface between LLMs and real-world applications~\cite{api_bank,toollm,openai_function_calling,vllm_tool_calling}.
Instead of returning only free-form text, the model should produce a structured function invocation, commonly a JSON object containing a function name and its arguments.
Such outputs are used in tool execution, API orchestration, database queries, workflow automation, and data cleaning, where the result should be both meaningful and valid under a predefined schema~\cite{json_schema_2020_12,openai_structured_outputs,vllm_structured_outputs}.

Modern agent systems therefore rely on \emph{constrained decoding} to enforce structural correctness~\cite{anthropic_strict_tool_use,openai_help_function_calling}.
Constrained decoding works by checking, at each token generation step, which next tokens can still lead to a valid output.
Tokens that would violate the target format or function schema are masked out before sampling, so the model can only choose from legal next tokens~\cite{rfc8259,json_schema_2020_12,openai_structured_outputs}.
This is useful because an invalid function call can fail parsing, crash a tool executor, or trigger costly repair and retry logic.

% This cost matters more in modern high-throughput agent serving.
Current underlying engines for LLM agent serving, such as vLLM and SGLang, improve throughput by batching many requests together, storing each request's KV cache in the GPU memory, and updating the batch as requests arrive and finish (continuous batching)~\cite{orca,vLLM,sglang,sarathi,distserve,flexgen,alpaserve}.
On top of them, agent function call serving adds \emph{schema heterogeneity}: different users may call different tools, and each request may carry a different function-call schema.
For example, the BFCL function-calling benchmark~\cite{bfcl} contains 1,053 multi-function calling requests that map to 273 unique schemas.
% after schema conversion.
Therefore, a realistic serving batch may contain many requests, many active schemas, and many independent constraint states.
Under this large-batch multi-schema serving, constrained decoding should be evaluated not only by whether it guarantees valid output, but also by whether it sustains \emph{high completion-token throughput (i.e., Tokens Per Second, TPS)}.

Fig.~\ref{fig:constraint-decoding-agent} shows the execution workflow of constraint decoding in agent function call serving.
The tool schemas are pre-compiled into the host main memory.
Given a user request, the agent provides the LLM with a prompt and a required tool schema.
The LLM then decodes one token at a time.
At each step, the model computes logits on the GPU, while the constrained decoding backend computes a valid-token mask from the current partial output and the schema.
% In most of the existing systems~\cite{xgrammar,xgrammar2,efficient_guided_generation}, 
This schema-guidance logic is typically executed on the CPU in existing constrained-decoding backends~\cite{xgrammar,xgrammar2,efficient_guided_generation}.
The GPU cannot launch the next decode iteration until the valid-token information is ready.
% .so the CPU-side constraint step becomes part of the critical path.
% However, unlike schema parsing or prompt construction,constrained decoding is not a one-time preprocessing step.
% Since the CPU-oriented constrained decoding process runs inside every autoregressive decoding iteration, a small per-token cost can become a bottleneck.

Existing constrained decoding backends, including XGrammar~\cite{xgrammar,xgrammar2}, Outlines~\cite{efficient_guided_generation}, and Guidance-style backends~\cite{llguidance,lm_format_enforcer,vllm_structured_outputs_082}, 
% provide useful correctness guarantees but are not optimized for this serving regime.
have low throughput under realistic large-batch multi-schema agent serving.
Our investigations with batch size 256 and 64 active schemas on one NVIDIA RTX 6000 Ada GPU show that 
XGrammar can only reach 3.78K completion tokens/s, while the oracle unconstrained decoding reaches 7.13K tokens/s.
% XGrammar and Guidance reach only 3.78K and 3.60K completion tokens/s, respectively, while unconstrained decoding reaches 7.13K completion tokens/s.
The main reason is that these backends keep schema guidance of constraint decoding on the CPU.
As shown in the right part of Fig.~\ref{fig:constraint-decoding-agent}, at each decode step, the serving engine has to wait for CPU-side parser or grammar state updates before the next GPU iteration can proceed, which creates a GPU idle interval that we refer to as a \emph{GPU bubble}.
% We refer to the exposed GPU idle interval as a \emph{GPU bubble}.

An intuitive approach is to offload the constrained decoding process onto the GPU.
This is non-trivial because constrained decoding is a symbolic state machine problem~\cite{hopcroft_automata,aho_compilers}, while GPUs are best at regular and massively parallel numeric work.
General-purpose PDA-based and parser-based constrained decoding backends~\cite{xgrammar,pre3,xgrammar2} maintain stack-like parser states and perform request-dependent grammar traversal. 
Such irregular control flow is hard to execute efficiently for many requests within a single GPU kernel.

We observe that function-call schemas are more regular than arbitrary grammars under the fixed key orders, bounded nesting depth, and primitive argument types, making them suitable for representation as Deterministic Finite Automata (DFA)~\cite{hopcroft_automata,aho_compilers}, which have the potential to be efficiently executed on GPUs.
% However, we find that the function-call schemas are more regular than arbitrary grammars.
For example, a weather-query tool schema with fields such as \texttt{name}, \texttt{city}, and \texttt{date} mainly constrains the output to a fixed JSON skeleton with a small number of typed argument fields.
% Under the limited expressiveness commonly required by practical function-call schemas, 
% such as 
% Under the fixed key orders, bounded nesting depth, and primitive argument types of required by practical function-call schemas, 
% these constraints can be effectively represented by deterministic finite automata (DFA)~\cite{hopcroft_automata,aho_compilers}.
% A DFA has a finite set of states, and after each generated token it moves from the current state to a next state or to a rejecting state.
% For constrained decoding, this means legality can be checked by a table lookup.
% Conceptually, a dense DFA table is a rectangular \emph{states} $\times$ \emph{vocabulary} matrix.
% The current DFA state selects a state entry, a candidate token selects a token entry, and the table returns either the next DFA state or a rejecting transition.
Moreover, a DFA has a finite set of states and moves to a next state or rejecting state per token.
For constrained decoding, legality is a table lookup, i.e., a \emph{states} $\times$ \emph{vocabulary} matrix. 
% Given current state and candidate token, it returns the next state or rejection.
% This table view explains both the opportunity and the challenge.
This table lookup is a good fit for GPU execution, i.e., many requests and many candidate tokens can be checked in parallel, and it can run alongside existing GPU attention and decoding optimizations~\cite{flashattention,speculative_decoding,specinfer}.

Two challenges still exist for applying the DFA for constraint decoding in GPU memory. 
1) A naive schema representation consumes a large amount of GPU memory, competing for space with model weights and KV caches, and thus needs to be compact.
For example, with a typical tokenizer of 151K tokens, a dense states $\times$ vocabulary table (even for a schema with only hundreds of states) already occupies hundreds of megabytes of GPU memory per schema, which quickly becomes unsustainable as the number of schemas grows.
% Second, the schema representation should be compact enough to keep many schemas resident on the GPU without occupying too much memory for model weights and KV cache.
% Modern LLM tokenizers expose roughly 151K token IDs, so a dense \emph{states} $\times$ \emph{vocabulary} table becomes large once many schemas are resident on the GPU.
2) A naive method to maintain per-request DFA state under continuous batching for LLM serving is to launch a separate constraint GPU kernel for each request. This leads to a large amount of launching and scheduling overhead. An appropriate method is required to track per-request constraint state across batch changes while processing all active requests in batches.

To address the above challenges, we introduce \textbf{FACT}, a GPU-oriented constrained decoding system for large-batch function-call serving.
FACT consists of two modules.
The Compact Schema Builder precompiles registered function-call schemas into tokenizer-aware DFA tables and lowers repeated token-transition columns into compact L1/L2 tables to reduce GPU memory usage.
The GPU Batch Constraint Executor maps changing active requests to persistent request slots, and invokes batched GPU kernels for valid-token masking and DFA-state updates, to reduce request-by-request constraint execution overheads.
Specifically, this paper makes three main contributions:
\begin{itemize}
    \item \textbf{Identifying that existing CPU-centric constrained decoding backends achieve low throughput under large-batch multi-schema function calling.} This motivates us to offload schema guidance to the GPU and exposes challenges in table memory footprint and continuous-batch state updates.

    \item \textbf{The design of a Compact Schema Builder for function-call schemas.} It compiles registered schemas into tokenizer-aware DFA tables and lowers them into two-level token-class transition tables, reducing lookup-table GPU memory footprint while preserving strict schema validity.

    \item \textbf{The design of a GPU Batch Constraint Executor that performs batched mask generation and DFA-state updates on the GPU.} It maps active requests to persistent request slots and invokes batched GPU kernels to process all requests together, eliminating request-by-request constraint execution overhead.
\end{itemize}

We implement FACT on top of vLLM~\cite{vLLM} and evaluate it on BFCL-derived multi-schema function-calling workloads~\cite{bfcl}.
% Across the end-to-end serving sweep, 
Evaluation results show that FACT improves the TPS by 2.02$\times$ on average compared with prior state-of-the-art constrained-decoding backends, while preserving 100.00\% schema-valid function-call outputs in the accuracy evaluation.

\section{Background and Related Work}
\label{sec:background}

In this section, we first introduce the strict agent function call serving and continuous batching.
Then, we explain how function-call schemas can be compiled into tokenizer-aware DFA tables.
Finally, we compare representative constrained decoding backends and discuss why FACT uses a reduced DFA-table design for GPU execution.

\subsection{Strict Function Call Serving and Continuous Batching}
\label{sec:bg-function-call-serving}

LLM serving executes autoregressive generation in two phases.
The \emph{prefill} phase processes the input prompt and builds the initial KV cache, while the \emph{decode} phase repeatedly runs one-token iterations that append the next generated token.
Modern serving engines improve throughput by batching many active requests on the GPU and using continuous batching, where new requests are admitted and completed requests leave between decode iterations~\cite{orca,vLLM,sglang,sarathi,distserve}.

In agent workflows, function calling connects LLMs with external tools, APIs, databases, and services, but generating a function call requires structured output rather than only free-form text~\cite{toolformer,api_bank,toollm,patil2024gorilla,bfcl}.
Current engines already support strict function-call or structured-output modes.
For API-based systems, OpenAI exposes function-calling and structured-output options that let users attach schemas to requests~\cite{openai_function_calling,openai_structured_outputs}.
For open-sourced systems, vLLM supports tool-calling and structured-output interfaces in its serving stack~\cite{vllm_tool_calling,vllm_structured_outputs}.

Strict function-call serving turns generation into a constrained decoding problem.
At every decode step, the serving stack should remove tokens that would make the partial output impossible to complete into a schema-valid call.
Concretely, a schema-guidance backend inspects the current output prefix, identifies the vocabulary tokens that can still lead to a valid function call, masks all other logits, and lets the sampler choose from the remaining tokens.
Thus, strict schema enforcement is not an offline check after generation, but a per-token operation on the decoding critical path.

In summary, strict function-call serving is becoming a common requirement in both API-based and open-source LLM serving.
FACT focuses on the open-sourced vLLM setting. In detail, an upstream application selects the tool schema for a request, the serving request carries the corresponding schema identity, the backend uses continuous batching, and the constrained decoder keeps every emitted token valid without breaking the batched GPU decode loop.

\begin{table*}[!t]
\refstepcounter{table}
\label{tab:backend-comparison}
\centering
{\footnotesize TABLE~\thetable\par}
\vspace{0.25em}
{\normalfont\footnotesize Comparison of representative constrained decoding backends.\par}
\vspace{0.5em}
\scriptsize
\setlength{\tabcolsep}{3.0pt}
\renewcommand{\arraystretch}{1.28}
\newcommand{\compactyes}{\begingroup\setlength{\fboxsep}{0pt}\colorbox{FACTTableFill}{\makebox[0.065\textwidth][c]{\rule[-0.45ex]{0pt}{2.25ex}\textcolor{FACTTableGreen}{\ensuremath{\boldsymbol{\surd}}}}}\endgroup}
\newcommand{\compactno}{\makebox[0.065\textwidth][c]{\rule[-0.45ex]{0pt}{2.25ex}}}
\newcommand{\effhigh}{\begingroup\setlength{\fboxsep}{0pt}\colorbox{FACTTableFill}{\makebox[0.075\textwidth][c]{\rule[-0.45ex]{0pt}{2.25ex}\textcolor{FACTTableGreen}{\textbf{High}}}}\endgroup}
\newcommand{\effmedium}{\makebox[0.075\textwidth][c]{\rule[-0.45ex]{0pt}{2.25ex}\textcolor{orange!75!black}{\textbf{Medium}}}}
\newcommand{\efflow}{\makebox[0.075\textwidth][c]{\rule[-0.45ex]{0pt}{2.25ex}\textcolor{red!70!black}{\textbf{Low}}}}
\begin{tabular}{|>{\centering\arraybackslash}m{0.105\textwidth}|>{\centering\arraybackslash}m{0.215\textwidth}|>{\centering\arraybackslash}m{0.215\textwidth}|>{\centering\arraybackslash}m{0.065\textwidth}|>{\centering\arraybackslash}m{0.065\textwidth}|>{\centering\arraybackslash}m{0.075\textwidth}|>{\centering\arraybackslash}m{0.075\textwidth}|}
\hline
\textbf{Backend} &
\textbf{Core representation} &
\textbf{Mask/state location} &
\shortstack{\textbf{GPU}\\\textbf{friendly}} &
\shortstack{\textbf{Batch}\\\textbf{masking}} &
\shortstack{\textbf{Batch state}\\\textbf{updating}} &
\shortstack{\textbf{Large-batch}\\\textbf{efficiency}} \\
\hline
XGrammar~\cite{xgrammar,xgrammar2} & PDA-style grammar matcher & CPU grammar state and masks & \compactno & \compactno & \compactno & \effmedium \\
\hline
Outlines~\cite{efficient_guided_generation,outlines} & finite-state / token index & CPU per-request mask/update & \compactyes & \compactno & \compactno & \efflow \\
\hline
Guidance~\cite{llguidance,lm_format_enforcer,typechat} & parser and token tree/trie & CPU parser state and masks & \compactno & \compactno & \compactno & \effmedium \\
\hline
FACT & reduced tokenizer-aware DFA tables & compact GPU tables and request slots & \compactyes & \compactyes & \compactyes & \effhigh \\
\hline
\end{tabular}

\end{table*}

\vspace{-1em}
\subsection{Compile Schemas to DFA Tables}
\label{sec:bg-dfa}

A deterministic finite automaton (DFA) is a finite-state representation for regular languages~\cite{hopcroft_automata,aho_compilers}.
For strict function-call serving, a schema compiler can turn a JSON-style tool schema into a tokenizer-aware DFA, as shown in Fig.~\ref{fig:dfa-token-table}.
Each DFA state summarizes where the partial output is in the structured function call.
For example, the decoder may be waiting for the opening object brace, the function name, the parameter object, a required argument key such as \texttt{"city"} or \texttt{"date"}, or the value of that key.
At each step, the current state and the next tokenizer token decide whether the token is legal.
If the token is legal, the DFA moves to the next state. Otherwise, the serving system masks that token before sampling.
After the sampler accepts one token, the request keeps the new DFA state and repeats this process for the next token.
The figure uses a small weather-tool schema as a running example, matching the schema style used in the system overview.
The state graph shows selected milestone states along one valid output path, rather than every tokenizer-level intermediate state.

\begin{figure}[ht]
    \centering
    \includegraphics[width=\linewidth]{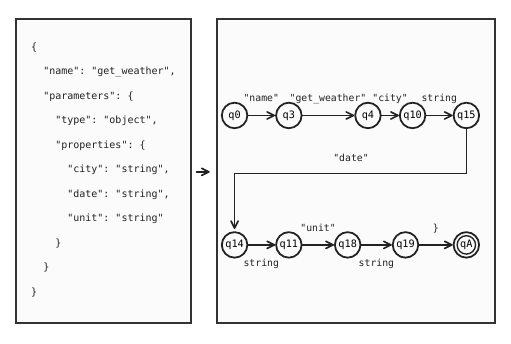}
    \vspace{-1.25em}
    \bodyfigcaption{DFA of strict function-call constraints. 
    A schema is compiled into a tokenizer-aware DFA whose states track JSON/function-call progress.
    The graph shows selected milestone states on one valid output path.}{fig:dfa-token-table}
    \vspace{-0.8em}
\end{figure}

DFA representation is a practical fit for function-call constraints because tool schemas are usually shallow.
In the popular BFCL-derived live-multiple corpus~\cite{bfcl}, the 273 compiled schemas have median and 90th-percentile object/array nesting depth of 2, with a maximum depth of four.
Intuitively, a shallow schema means the decoder only needs to remember a small number of nested JSON contexts, such as whether it is inside the argument object, a field name, or a field value.
This keeps the DFA size manageable while still checking every generated token against the schema.

% The same DFA view can be materialized as a state-by-token transition table.
% The vertical axis is the DFA-state dimension: each row corresponds to a state $q$.
% The horizontal axis is the tokenizer-vocabulary dimension: each column corresponds to one model token.
% The real vocabulary contains tens of thousands of tokens, and a full compiler output can contain additional states and transitions, so the figure only shows representative columns and states.
% Each table cell stores the next state for a legal token, or rejection for an illegal token.
% This dense table view is easy to execute because masking and state update become regular table lookups.
% It also reveals the main cost: a direct table has one entry for every state-token pair.
% At the same time, many token columns have identical transition behavior.
% For example, value tokens such as \texttt{Hong Kong}, \texttt{Paris}, \texttt{London}, \texttt{Tokyo}, and many omitted vocabulary tokens share the same full-DFA transition signature in this schema.
% They can therefore be represented as one token equivalence class rather than as separate dense columns.
% FACT uses this repeated structure later to store function-call DFA tables compactly on the GPU.

\vspace{-1em}
\subsection{Representative Constrained Decoding Backends}
\label{sec:bg-backends}

Existing constrained decoding backends share the same external role: compile a user-facing constraint, keep per-request runtime state, and provide a valid-token mask at each generation step.
They differ mainly in the formalism used to represent the constraint.
Earlier constrained-decoding work enforces lexical, logical, syntactic, or grammar constraints by modifying the decoding search or by checking parser states during generation~\cite{neurologic_decoding,post2018fast,picard,synchromesh,grammar_constrained_decoding}.
Outlines compiles regular constraints, JSON schemas, or derived regular expressions into finite-state representations with tokenizer-aware indexes~\cite{efficient_guided_generation,outlines}.
XGrammar uses a grammar matcher that behaves like a pushdown automaton (PDA) for context-free grammars and JSON-style structured outputs~\cite{xgrammar,xgrammar2}.
Guidance-style systems combine parser state with tokenizer-aware data structures, such as token trees or tries, to map parser continuations into legal vocabulary tokens~\cite{llguidance,lm_format_enforcer,typechat}.

The representation determines how naturally the backend maps to GPUs.
PDA- and parser-tree-based approaches support expressive grammars, but their runtime state includes stack operations, recursive parser context, or pointer-heavy tree traversal.
Those operations are heterogeneous across requests and are usually maintained on the CPU, so they are hard to batch into regular GPU kernels.
DFA-based representations are more GPU-friendly because each request has a finite state and each candidate token can be checked through table lookup.
However, Outlines remains slow in this serving setting because its finite-state/token-index logic is still executed as per-request CPU work and does not provide the compact GPU-resident, batched transition-table execution that FACT targets.

In summary, FACT chooses a GPU-friendly DFA-style constraint representation for function-call decoding constraints, and reduces tokenizer-aware DFA tables rather than storing naive dense DFA tables.
It supports GPU batch masking and GPU-resident state update, so per-token constraint work can follow the batched execution pattern required by continuous batching.
Table~\ref{tab:backend-comparison} summarizes these capability differences between representative constrained decoding backends and FACT.

% \begin{figure*}[!t]
%     \centering
%     \setlength{\belowcaptionskip}{-2.95em}
%     \begin{minipage}[b]{0.39\textwidth}
%         \centering
%         \includegraphics[width=\linewidth]{figures/exp/motivation/obs1_obs2_s32_serving_bubble.pdf}
%         \vspace{-0.4em}
%         {\small\textbf{(a) Profiled GPU bubble}}
%     \end{minipage}
%     \hfill
%     \begin{minipage}[b]{0.58\textwidth}
%         \centering
%         \includegraphics[width=\linewidth]{figures/exp/motivation/obs2_xgrammar_b256_s16_bubble_timeline.pdf}
%         {\small\textbf{(b) Bubble timeline}}
%     \end{minipage}
%     \caption{Existing constrained decoding backends expose GPU bubbles. (a) At 32 active schemas, bars show GPU bubble ratios computed from per-iteration timing and attributed with timeline/flame-graph profiling. (b) Representative XGrammar timeline at $B=256$ and $S=16$: CPU-side masking can overlap with the current GPU decode, but its exposed tail delays the next decode launch.}
%     \label{fig:obs1-bubbles}
% \end{figure*}

\vspace{-1em}
\section{Motivation}
\label{sec:motivation}

In this section, we first investigate why existing CPU-centric constrained decoding backends create GPU bubbles in large-batch multi-schema function-call serving.
Then, we analyze the two challenges of offloading DFA-style constrained decoding onto GPUs.
% compactly storing many schema tables and executing per-request constraint state updates under continuous batching.
% including request-carried schemas need fast online compilation, dense DFA table growth and reduction opportunities, and per-request constraint states that must survive continuous-batching changes.

\begin{figure*}[!t]
    \centering
    \begin{minipage}[t]{0.39\textwidth}
        \centering
        \vspace{0pt}
        \makebox[\linewidth][c]{\raisebox{0pt}[1.36in][0pt]{\includegraphics[width=0.92\linewidth]{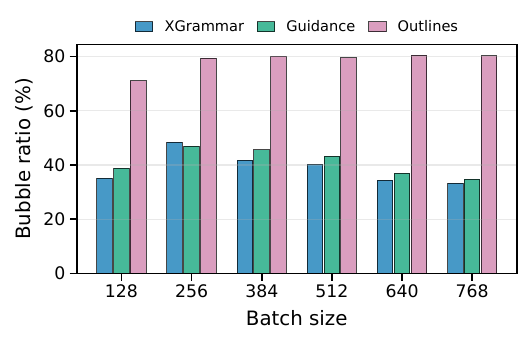}}}
        \vspace{0.15em}
        \mbox{\small\textbf{(a) Profiled GPU bubble}}
    \end{minipage}
    \hfill
    \begin{minipage}[t]{0.58\textwidth}
        \centering
        \vspace{0pt}
        \makebox[\linewidth][c]{\raisebox{0pt}[1.36in][0pt]{\includegraphics[width=\linewidth]{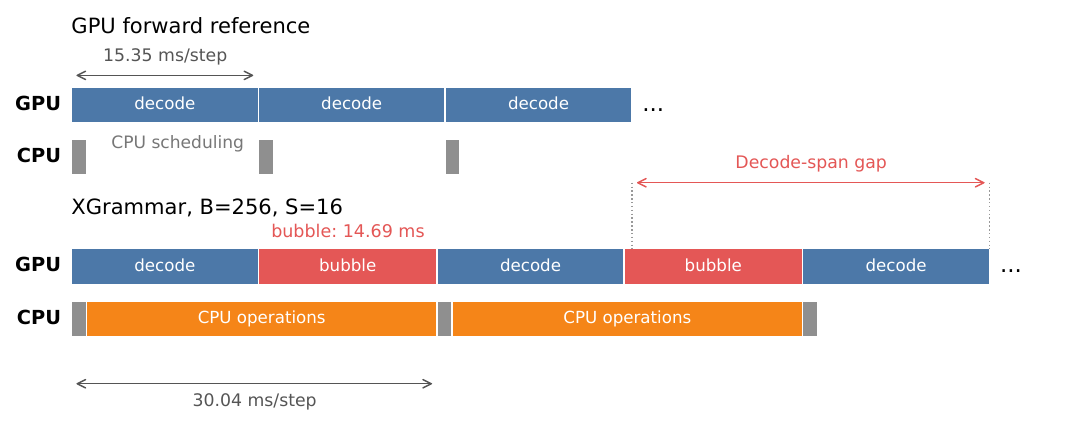}}}
        \vspace{0.15em}
        \mbox{\small\textbf{(b) Bubble timeline}}
    \end{minipage}
    \bodyfigcaption{Existing constrained decoding backends expose GPU bubbles. 
    (a) The GPU bubble ratios of different constrained decoding backends at 32 active schemas.
    % computed from per-iteration timing and attributed with timeline/flame-graph profiling. 
    (b) Representative XGrammar timeline profiling at $B=256$ and $S=16$. CPU-side operations'
    % can overlap with the current GPU decode, but its 
    exposed tail delays the next decode launch.}{fig:obs1-bubbles}
    \vspace{-0.8em}
\end{figure*}

\vspace{-1em}
\subsection{CPU-oriented Constrained Decoding Creates GPU Bubbles}

Strict structured generation adds work to every decode step.
To quantify the serving impact, we construct a controlled multi-schema function-call workload using BFCL-derived schemas~\cite{bfcl}, and evaluate it on one NVIDIA RTX 6000 Ada GPU.
For Fig.~\ref{fig:obs1-bubbles}(a), we randomly select 32 schemas from the BFCL-derived schema corpus and assign one schema to each request in the serving batch.
The batch size controls the number of concurrent requests, while this fixed schema count controls the degree of schema heterogeneity.

Fig.~\ref{fig:obs1-bubbles}(a) shows the GPU bubble ratio of XGrammar, Guidance, and Outlines on top of vLLM~\cite{vLLM}.
% \textcolor{red}{Waph attributes CPU samples to backend mask/runtime functions.
For each token batch iteration, we define the bubble ratio as $T_{\mathrm{bubble}}/(T_{\mathrm{gpu}}+T_{\mathrm{bubble}})$, where $T_{\mathrm{gpu}}$ is the model decode time and $T_{\mathrm{bubble}}$ is the exposed CPU-side tail after the GPU decode completes.
% For the batch-size sweep in Fig.~\ref{fig:obs1-bubbles}(a), we compute the same ratio from per-iteration timing, using the unconstrained run as the model-only decode baseline and the timeline/flame-graph profiles to verify that the extra critical-path time is structured-output work rather than model execution.
% \begin{figure*}[!t]
%     \centering
%     \includegraphics[width=0.80\textwidth]{figures/exp/motivation/obs2_online_compilation.pdf}
%     \caption{Request-carried schemas require an online compilation path. 
%     (a) An example cold-schema compilation timeline using the Outlines backend. Schema-to-DFA compilation begins during prompt prefill, but it cannot be fully hidden before the first decode step needs the compiled constraint, leading to visible request-path wait.
%     % Its latency extends past the first decode point becomes visible wait. The annotated times report the average cold-schema path. 
%     % (b) BFCL-derived live-multiple function-calling requests contain repeated schemas after normalization, so cache hits can avoid recompilation for common schemas.
%     (b) The cumulative distribution of unique schemas across requests in the BFCL dataset.
%     }
%     \label{fig:obs2-online-compilation}
% \end{figure*}
We can observe that the bubble ratios are substantial across existing backends under various batch sizes. On average, the bubble ratios of XGrammar, Guidance, and Outlines are 38.90\%, 41.10\%, and 78.50\%, respectively.

To understand the root cause of GPU bubbles, Fig.~\ref{fig:obs1-bubbles}(b) presents a timeline profile of XGrammar at $B=256$ and $S=16$. 
We can observe that the structured decoding step takes 30.04ms in total: the GPU transformer decode portion is 15.35ms, while the remaining 14.69ms is exposed GPU idle time as the CPU performs mask computation, state update and other operations.
% The CPU flame graph shows the same bottleneck from the CPU side: structured mask/runtime functions account for the dominant backend-specific samples in the profiled decode window.
At each decode iteration, vLLM first runs the model on the GPU, then calls the constrained-decoding backend to compute or update the legal-token mask before the next iteration can launch~\cite{vLLM,vllm_structured_outputs_082}.
Since different requests in the same batch may use different schemas, the backend has to maintain and advance many independent constraint states on the CPU. When this CPU-side work exceeds the GPU execution time, the GPU stalls before launching the next decode step which leads to the GPU bubbles.

\textit{The above investigations motivate us to offload CPU-side operations to a batched GPU executor, to eliminate the GPU bubbles during the LLM inference.}

\vspace{-1em}
\subsection{Challenges of Offloading Constrained Decoding onto GPU}

A DFA representation makes GPU offloading reliable because token-level constraint enforcement becomes regular table access rather than recursive parsing.
For a request in DFA state $q$, each candidate token $v$ only needs to query whether the transition $\delta(q,v)$ is valid and, after sampling, update the state to the selected next state~\cite{hopcroft_automata,aho_compilers}.
Across a serving batch, these queries are independent across requests and vocabulary tokens, so mask generation and state updates can be expressed as batched GPU table lookups.

However, directly applying DFA-style constraints on the GPU still exposes two practical challenges.
First, dense DFA tables can consume enough GPU memory to compete with model weights and KV caches.
Second, continuous batching requires each request's DFA state to persist across decode steps, but a naive GPU implementation can introduce many small per-request GPU kernel launches.

\begin{figure}[!t]
    \centering
    \includegraphics[width=0.90\linewidth]{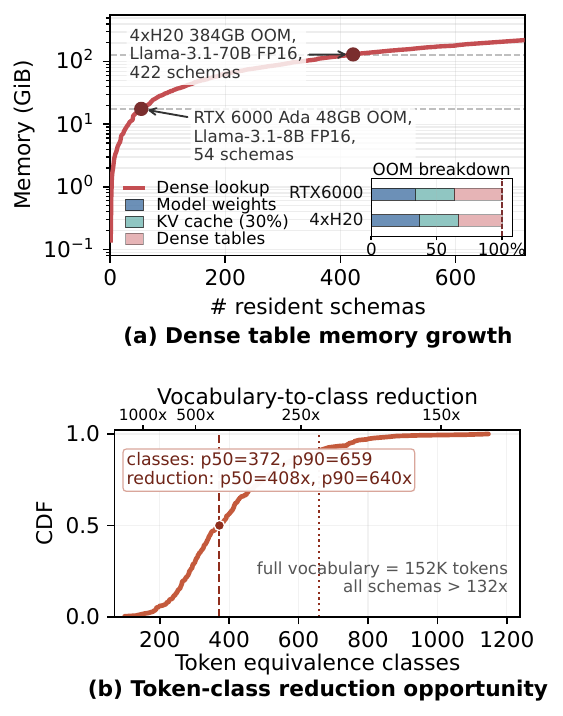}
    \bodyfigcaption{
    DFA lookup tables for function-call schemas are large but compressible. 
    (a) Dense tables quickly exhaust GPU memory as resident schemas accumulate. 
    (b) Token equivalence classes reduce the tokenizer dimension by hundreds of times.
    }{fig:obs3_limited_nesting}
    \vspace{-2em}
\end{figure}

\subsubsection{Function-call Schemas Occupy A Large Amount of GPU Memory}

Once schemas are compiled into tokenizer-aware DFA tables, the next question is whether their compiled artifacts can remain resident on the GPU at serving scale.
A direct dense DFA table is simple to execute: the current DFA state and candidate token index select a transition entry~\cite{hopcroft_automata}.
However, the table size grows with the number of states times the model vocabulary size, so dense tables quickly compete with model weights and KV cache.

Fig.~\ref{fig:obs3_limited_nesting}(a) shows the total GPU memory space usage with the increase of resident schemas.
% randomly accumulates Dense table footprints across resident schemas.
% The resulting curve is near-linear: 
We can observe that, with KV cache reserve fixed at 30\% of GPU memory, the GPU memory usage reaches the 48~GB RTX 6000 Ada budget with Llama-3.1-8B FP16 weights after 54 schemas, and reaches the 4$\times$H20 384~GB budget with Llama-3.1-70B FP16 weights after 422 schemas.
Thus, an uncompressed state-by-token representation makes GPU memory exhaustion a bottleneck in agent serving.

Fig.~\ref{fig:obs3_limited_nesting}(b) shows that function-call schemas also expose the opportunity to avoid this dense representation on the token dimension.
As introduced in Section~\ref{sec:bg-dfa}, a token equivalence class groups vocabulary tokens that have the same full-DFA transition behavior from every DFA state. 
The CDF shows the compressed token dimension after this grouping: the median schema has 372 token equivalence classes and the 90th percentile has 659.
The top axis maps these class counts to the corresponding reduction from the full tokenizer vocabulary size.
Across the compiled schemas, the median vocabulary-to-class reduction is 407.70$\times$, and every schema reduces the token dimension by more than 132.23$\times$.

Therefore, hundreds of token classes replace a vocabulary dimension of more than 150K tokens, exposing the compressibility that dense state-by-vocabulary tables fail to exploit.

\textit{These observations motivate us to store schema artifacts as compressed token-class tables rather than dense state-by-vocabulary matrices, to reduce the GPU memory usage.}

\subsubsection{Per-Request Constraint State Updating Adds GPU Launch Overhead}
\label{motivation:per-request}

% Continuous batching adds one more runtime requirement.
With the continuous batching~\cite{orca,vLLM} commonly used in cloud LLM serving,
requests are admitted, retired, and reordered over time, but each request's DFA state should persist across decode steps.
% this is the same dynamic-batch scheduling model that motivates continuous batching in LLM serving systems~\cite{orca,vLLM}.
Therefore, a GPU implementation should not attach constraint state to a transient batch position.
It needs a stable per-request state location and a lightweight mapping from the current active batch to that persistent state.

A naive GPU implementation can satisfy this state-persistence requirement but still perform constraint processing request by request.
For each active request, the serving loop gathers that request's schema-table offsets and DFA state, launches a GPU kernel to mask invalid logits, samples a token, and launches another GPU kernel to update the DFA state.
Therefore, a batch with $B$ active constrained requests needs at least $2B$ small GPU launches per decode step.
This launch pattern removes CPU parser work from the mask computation itself, but it introduces a different critical-path cost: the server repeatedly prepares per-request tensors and serializes many small GPU launches before the next model decode iteration can proceed.

To quantify this effect, we run an experiment under the request-by-request GPU kernel launching mode with 64 active schemas on one NVIDIA RTX 6000 Ada GPU.
The experiment uses the same 
% compact schema tables and 
BFCL-derived multi-schema workload, but executes mask and state update GPU kernels request by request. Table~\ref{tab:obs4-request-loop-measured} shows that this mode saturates around 1.50K completion tokens/s as batch size increases.
For a typical example, the representative $B=256$ point reaches only 1.38K completion tokens/s, corresponding to a 184.84ms effective decode-iteration time.
After subtracting the unconstrained per-iteration time under the same batch size,
the estimated request-loop overhead is 148.94ms. 
This means a 4.15$\times$ overhead relative to the unconstrained per-iteration time.
Therefore, per-request GPU launches
dominate the decode step as serving batch size increases, even after the constrained decoding process has been offloaded onto the GPU.

\FloatBarrier

\begin{table}[!t]
    \refstepcounter{table}
    \label{tab:obs4-request-loop-measured}
    \centering
    {\footnotesize TABLE~\thetable\par}
    \vspace{0.25em}
    {\normalfont\footnotesize
    Overheads of the request-by-request GPU execution.
    % TPS is measured completion-token throughput.
    % Estimated Per-request Launch Overhead is computed as $B/\mathrm{TPS}-T_{\mathrm{model}}(B)$, where $T_{\mathrm{model}}(B)$ is the unconstrained model-only step time for the same batch size.
    % from Fig.~\ref{fig:obs1-bubbles}(a).
    \par}
    \vspace{0.5em}

    \centering
    % \small
    \scriptsize
    \setlength{\tabcolsep}{2pt}
    \renewcommand{\arraystretch}{1.05}
    \renewcommand{\tabularxcolumn}[1]{m{#1}}
    \begin{tabularx}{\linewidth}{@{}*{5}{>{\centering\arraybackslash}X}@{}}
    \toprule
    \textbf{\shortstack{Batch\\size}} &
    % \textbf{\shortstack{Mask \& Update\\Total Launches}} &
    \textbf{\shortstack{Kernel\\launches}} &
    \textbf{\shortstack{TPS\\(K)}} &
    \textbf{\shortstack{Request-loop\\overhead (ms)}} &
    \textbf{\shortstack{Overhead /\\iteration time}} \\
    \midrule
    128 & 256  & 1.27 & 75.03  & 2.89$\times$ \\
    256 & 512  & 1.38 & 148.94 & 4.15$\times$ \\
    384 & 768  & 1.46 & 210.12 & 4.02$\times$ \\
    512 & 1024 & 1.51 & 272.30 & 4.01$\times$ \\
    640 & 1280 & 1.49 & 348.72 & 4.29$\times$ \\
    768 & 1536 & 1.49 & 416.28 & 4.26$\times$ \\
    \bottomrule
    \end{tabularx}
    \vspace{-1.5em}
\end{table}

\textit{The above investigations motivate us to keep request constraint states in persistent locations and seek a GPU execution path that avoids request-by-request launches inside each decode step.}

% \vspace{-1.4em}

\begin{figure*}[!t]
    \centering
    \includegraphics[width=0.86\textwidth]{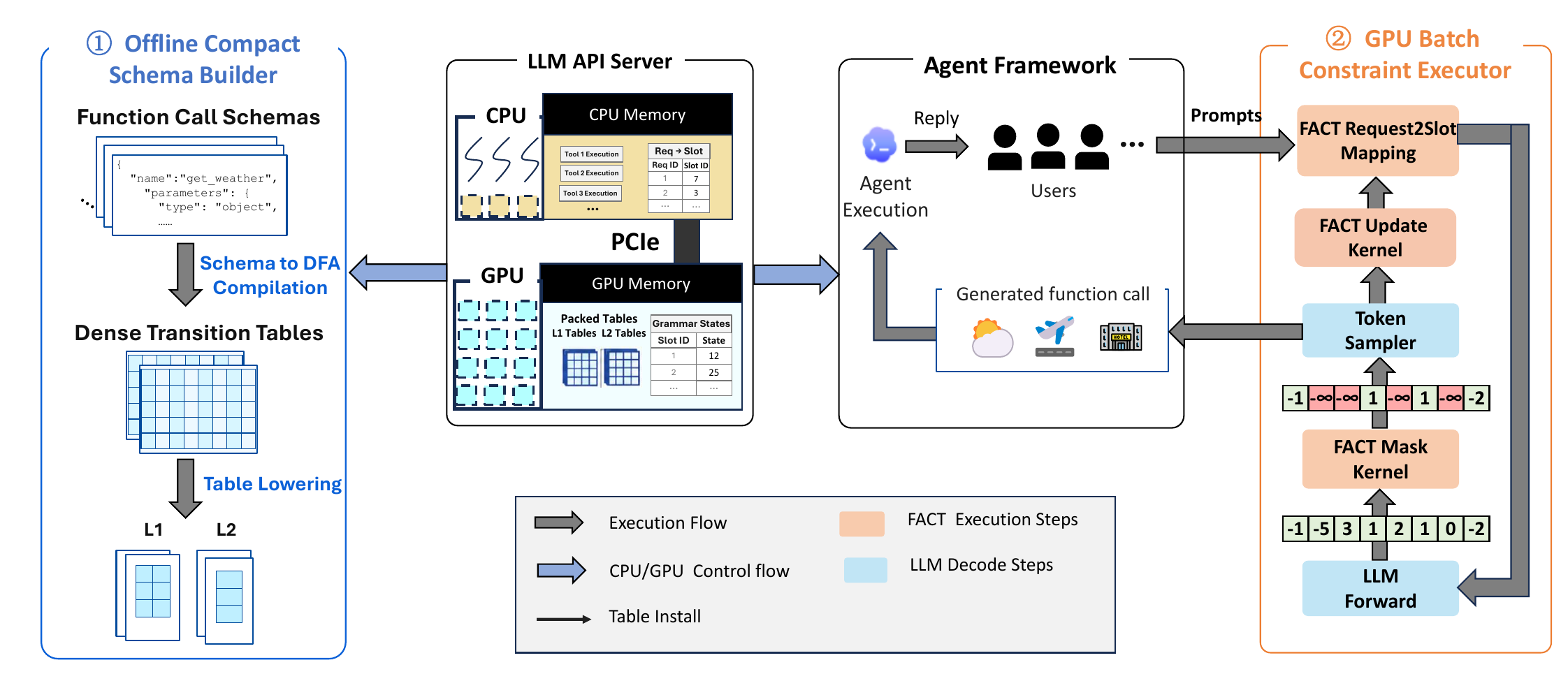}
    \bodyfigcaption{System overview of FACT. 
    The agent framework selects the function-call schema for each request and passes the prompt together with a schema identifier to the LLM API server. 
    The Compact Schema Builder precompiles registered function-call schemas into compact L1/L2 tables and installs them in GPU memory. 
    During decoding, the GPU Batch Constraint Executor maps active requests to persistent slots, masks invalid tokens before sampling, and updates per-request DFA states after sampling.}{fig:system-overview}
    \vspace{-1em}
\end{figure*}

\vspace{-1.2em}
\section{Design of FACT}
\vspace{-0.5em}
In this section, we first describe the system overview of FACT. Then, we introduce the design details of FACT's Compact Schema Builder and GPU Batch Constraint Executor.

\subsection{System Overview}
\label{sec:system-design}

FACT is a GPU-oriented constrained decoding engine for large-batch function-call serving. 
Fig.~\ref{fig:system-overview} shows the system overview. 
The upstream agent framework selects the function-call schema for each request and passes the prompt together with a schema identifier to the LLM API server.
FACT then enforces the selected schema with two components: an \textit{offline Compact Schema Builder}, which turns registered schemas into compact GPU-resident DFA tables, and an \textit{online GPU Batch Constraint Executor}, which applies these tables to active requests under continuous batching~\cite{orca,vLLM}.

FACT works with the following steps. 
1) During offline preparation, FACT's builder compiles registered function-call schemas into tokenizer-aware DFA tables, lowers them into compact L1/L2 tables, and installs the packed tables in GPU memory. 
2) When a request arrives, the upstream agent framework selects the corresponding schema, and FACT binds the request to a persistent executor slot that stores its current DFA state and schema-table offsets. 
3) At each decode step, FACT's executor reads the active request positions from the serving engine and launches a batched mask kernel to remove invalid next tokens from the logits. 
4) After sampling, the executor updates the DFA state of each constrained request according to the accepted token. 
5) When the request finishes, FACT returns the valid function-call result to the user. 
% through the normal serving path.

\vspace{-1.2em}
\subsection{Compact Schema Builder}
\label{sec:fast-schema-builder}
\label{sec:table-lowering}
\label{sec:compact-schema-builder}

FACT targets the bounded and non-recursive schema fragment used by the tool schemas in our workloads.
These schemas are expressive enough for common function-call interfaces but remain finite after the schema and tokenizer
are fixed. FACT enforces the constraints encoded in these schemas, without determining whether the selected function and argument values satisfy the user's intent. Unbounded
recursive schemas and application-level validation of requirements not encoded in the schema are outside FACT's scope.

The Compact Schema Builder builds these tool schemas into DFA tables and addresses the memory bottleneck of GPU-resident schema enforcement. 
However, a direct tokenizer-aware DFA table has one row per DFA state and one column per tokenizer token, so its memory footprint grows with both schema complexity and vocabulary size. 
As shown in Fig.~\ref{fig:fast-schema-builder}, the builder therefore follows three steps: it first constructs a tokenizer-aware DFA table, then lowers repeated token columns into L1/L2 tables, and finally packs all compact schema tables into a GPU schema pool.

\subsubsection{Tokenizer-Aware DFA Tables}
In order to give GPU kernels a regular lookup interface, the builder first constructs a nondeterministic finite automaton (NFA)~\cite{hopcroft_automata,aho_compilers} according to the schema structure: fixed values become character paths, alternatives become branches, and repeated elements become loops. The correctness argument follows structural induction: each basic fragment enforces its  constraints, and combining correct fragments preserves correctness. The NFA is then converted into a DFA and minimized without changing which strings it accepts. The builder then creates tokenizer-aware DFA tables, as shown in the left part of Fig.~\ref{fig:fast-schema-builder}. Since one token may contain several characters, it processes these characters through the DFA and stores the resulting state as \(\delta_S(q,v)\). Tokens that encounter an invalid transition are rejected. The table has one row per DFA state and one column per token. It preserves the DFA’s behavior while allowing GPU kernels to check tokens and update states through simple table lookups.

\begin{figure*}[!t]
    \centering
    \includegraphics[width=0.86\textwidth]{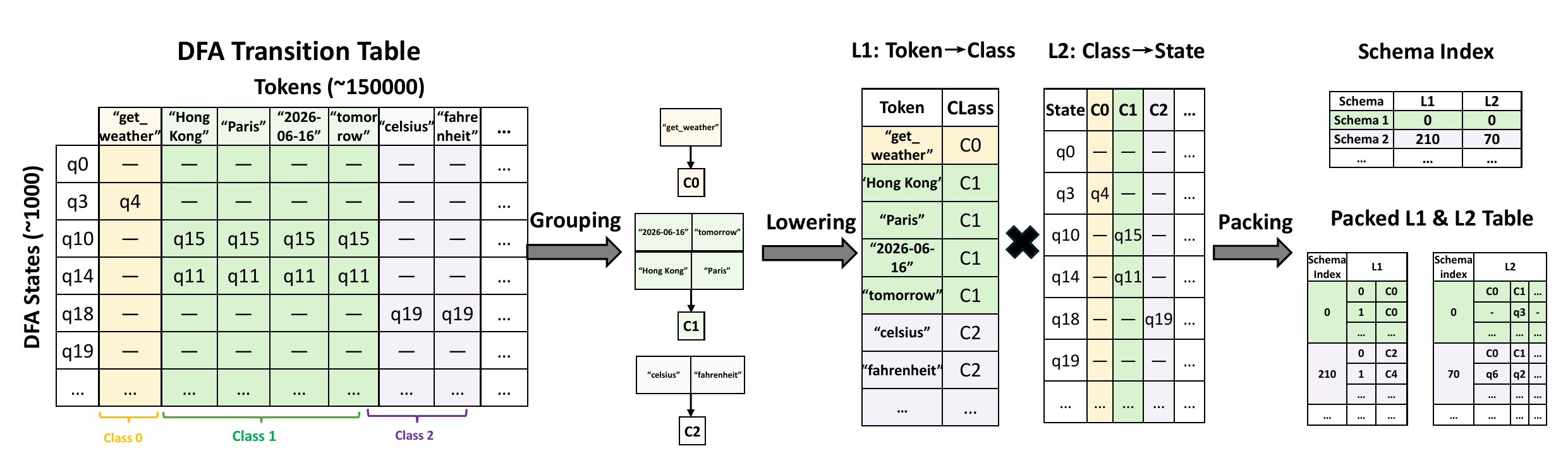}
    \bodyfigcaption{Design overview of the Compact Schema Builder. FACT first constructs a tokenizer-aware DFA transition table, groups token columns with identical full-DFA transition signatures into token classes, lowers the dense table into L1 and L2 tables, and packs multiple schemas into a GPU-resident schema pool indexed by schema id.}{fig:fast-schema-builder}
    \vspace{-1em}
\end{figure*}

The dense table is only an intermediate representation. 
Vocabulary size is large, and many columns carry redundant information. 
Function-call schemas often distinguish only a small number of semantic token roles at a given structural point (e.g., field names, value strings, and enum literals). 
Treating every vocabulary token as an unrelated column would store the same transition pattern many times.

\subsubsection{L1/L2 Lowering}
In order to reduce the GPU memory usage of this dense table, the builder next performs L1/L2 lowering, shown in the middle of Fig.~\ref{fig:fast-schema-builder}. 
Our key observation is that the transition table contains repeated token columns. For example, in a simple DFA accepting digit sequences, single-character tokens \texttt{1} and \texttt{2} have identical transitions from every state, so one shared column can represent both. Fixed-order fields and repeated value patterns can promote this sharing in function-call schemas. FACT merges columns only when their next states match across all DFA states.
For schema $S$, let $Q_S$ be its DFA-state set, $V$ be the tokenizer vocabulary, and $u,v \in V$ be two tokenizer tokens. 
The builder places $u$ and $v$ in the same token class when they have the same next state from every DFA state:
\vspace{-0.4em}
\begin{equation}
    u \equiv_S v
    \quad \Longleftrightarrow \quad
    \forall q \in Q_S,\; \delta_S(q,u) = \delta_S(q,v).
\end{equation}
Each equivalence group becomes a token class. 
Let $C_S$ denote the token-class set for schema $S$, $c_S(v) \in C_S$ denote the class of token $v$, and $\Delta_S(q,c)$ denote the next state for state $q$ and token class $c$. 
FACT then stores the transition relation with two tables:
\begin{equation}
    L1_S[v] = c_S(v),
    \qquad
    L2_S[q,c] = \Delta_S(q,c),
\end{equation}
where L1 maps a tokenizer token to its token class and L2 maps a DFA state and token class to the next state.

This compression preserves all transition information. It does not approximate the schema or relax the valid language. Tokens are grouped only when they have the same transition behavior for all DFA states in that schema. After grouping, a legality query can still be answered by first finding the token class and then checking the DFA transition for that class. The difference is that FACT stores one transition column per class rather than one column per tokenizer token.

The space reduction follows directly from the table shapes in Fig.~\ref{fig:fast-schema-builder}. 
A dense transition table requires $O(|Q_S||V|)$ entries for one schema. 
The lowered representation requires $O(|V|)$ entries for L1 and $O(|Q_S||C_S|)$ entries for L2. 
Because the number of token classes $|C_S|$ is much smaller than the vocabulary size $|V|$ for function-call schemas (median $|C_S|=372$ and 90th-percentile $|C_S|=659$ in our BFCL-derived corpus, compared with $|V|=151{,}665$ tokenizer tokens), L1/L2 lowering keeps the lookup table regular while reducing the per-schema GPU memory footprint.The compression ratio depends on repeated transition columns. Many different fixed strings, enum values, or token-specific constraints can produce distinct columns and reduce sharing. In the worst case, every token forms its own class: L2 then has the same number of entries as the dense table, with additional storage for L1. 
In order to serve many schemas without rebuilding tables at runtime, the builder finally packs the L1/L2 tables from multiple schemas into the GPU schema pool shown on the right side of Fig.~\ref{fig:fast-schema-builder}. 
The packed pool is organized around schema ids: each registered schema has metadata that identifies its L1 region, L2 region, number of token classes, vocabulary metadata, and initial DFA state. 
These details are stable once the schema is compiled. 
Requests that use the same schema therefore point to the same immutable table regions.
This packed layout gives GPU Batch Constraint Executor a stable schema-id and table-offset interface, so the executor can focus on per-request DFA state and batched mask/update execution.

\subsubsection{Handling out-of-spec inputs and execution}
 Unsupported schema constructs must be converted into semantically equivalent supported forms or rejected. Serving failures (e.g. OOM, timeouts) are handled by the serving engine. Even under normal serving, model-level errors such as incorrect tool choices, inappropriate argument values, or schema-permitted repetition remain possible. This is the common problem for all constraint decoding methods. FACT ensures valid JSON and compliance with the supported schema constraints, enabling programmatic validation and feedback-driven retries.

\vspace{-1em}
\subsection{GPU Batch Constraint Executor}

Based on the precompiled schema tables, the GPU Batch Constraint Executor addresses the online execution process. 
The challenge is twofold. 
First, the serving engine stores logits by transient active-batch positions, but DFA state belongs to request identity. 
Second, launching mask and update kernels separately for each request would reintroduce the per-request overhead observed in Section~\ref{motivation:per-request}. 
Therefore, FACT separates persistent request slots from transient active positions and executes mask/update work in batches, as shown in Fig.~\ref{fig:batched-gpu-execution}. 
The figure shows the two parts of the executor: request-to-slot mapping for continuous batching, and batched mask/update execution around sampling.

\label{sec:batched-gpu-execution}

\subsubsection{Index Mismatch in Continuous Batching}
As shown in Fig.~\ref{fig:batched-gpu-execution}(a), the first problem is an index mismatch between the LLM serving engine and the constraint executor.
The model forward pass writes logits by current active-batch position, but the constraint state is owned by a request and should survive across decode steps.
Under continuous batching, the same request may appear at different active-batch positions as other requests enter or leave the batch.
If a system indexes DFA state directly by the active-batch position, then a request movement can make the next step read another request's state or overwrite the wrong state.

Two straightforward alternatives also have limitations.
One option is to keep DFA state on the CPU in a request-id map and rebuild the constraint mask for each active request at every step.
This preserves correctness, but moves the per-token constraint work back to CPU-side request processing and synchronization, which is the bottleneck FACT tries to avoid.
Another option is to offload each request independently to GPU.
This keeps mask generation and state update on the GPU, but it launches separate mask and update kernels for many requests in every decode step, reintroducing the per-request launch overhead observed in Section~\ref{motivation:per-request}.
The executor therefore needs a representation that keeps request-owned state stable, addresses logits through active-batch positions, and batches the GPU mask/update work across requests.

\begin{figure}[!t]
    \centering
    \includegraphics[width=\linewidth]{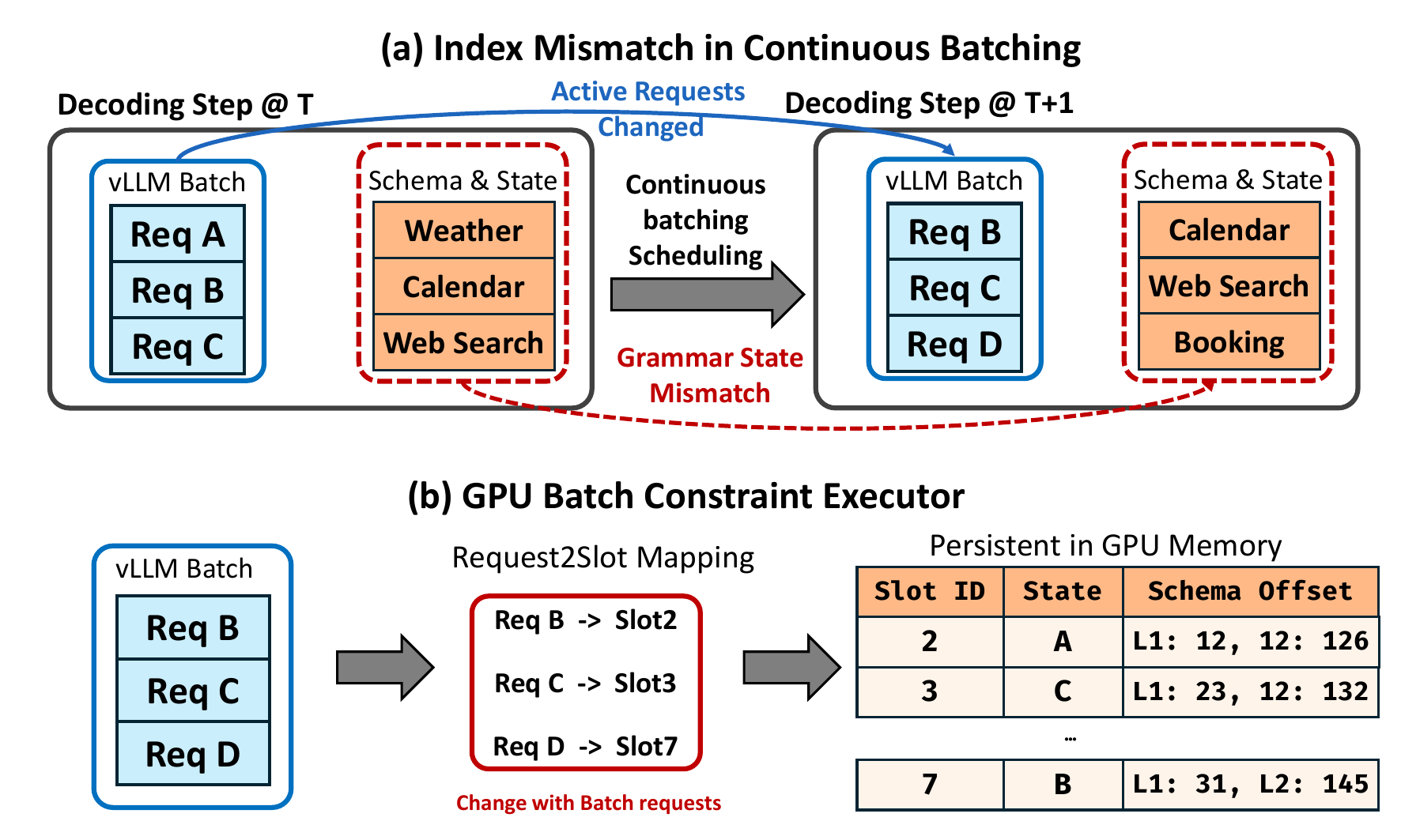}
    \bodyfigcaption{Design overview of the GPU Batch Constraint Executor. Continuous batching changes the active request positions between decode steps, while each request's DFA state should persist. FACT therefore maps active requests to persistent slots, applies batched mask kernels before sampling, and commits state updates after sampled tokens are accepted by the scheduler.}{fig:batched-gpu-execution}
    \vspace{-1em}
\end{figure}

\subsubsection{GPU Batch Constraint Executor}
FACT resolves the index mismatch with the request-to-slot mapping shown in Fig.~\ref{fig:batched-gpu-execution}(b).
When a constrained request is admitted, the executor allocates a persistent slot and initializes it with the request's schema id, schema-table offsets, and current DFA state.
At each decode step, FACT rebuilds only two small mappings for the currently active constrained requests:
\begin{equation}
    \texttt{request\_pos}[i] = p,
    \qquad
    \texttt{request\_slot}[i] = s.
\end{equation}
where $i$ is the local constrained-request index in the current step, $p$ identifies the current position in the logits tensor, and $s$ identifies the persistent slot.
The active-batch position may change from step to step, but the slot remains tied to the request until it finishes.
Thus, the DFA state follows the request rather than the batch position.

FACT then uses this mapping to run the batched mask path before sampling.
For each active constrained request and candidate token, the kernel uses \texttt{request\_pos} to locate the logit entry and \texttt{request\_slot} to locate the request's DFA state and schema-table offsets.
It first maps the tokenizer token to a token class through L1, then checks the L2 transition from the current DFA state.
If the transition is illegal, FACT masks the corresponding logit. Otherwise, the token remains available to the sampler.
Different requests may point to different packed schema-table regions, but the GPU work remains the same batched lookup-and-mask operation.

After sampling, FACT runs a batched state-update path over the same active constrained requests.
For each emitted token, the update kernel repeats the L1/L2 lookup and writes the next DFA state back to the persistent slot.
The next decode step therefore starts from the correct request-owned state, while the serving engine remains free to admit, remove, and reorder requests under continuous batching.

\vspace{-1em}
% \subsection{Mechanism-Level Comparison with CPU-Based Backends}
% \label{sec:mechanism-comparison}
% Despite CPU/GPU overlap, CPU mask generation, grammar-state updates, and request post processing can still cause GPU bubbles in existing backends (Fig.~\ref{fig:revision-profile}). FACT instead performs masking and grammar-state advancement on the GPU, with persistent slots maintaining request states across batch changes. This removes the per-step CPU dependencies for these operations and reduces the resulting GPU bubbles.

% Direct GPU offloading faces two challenges. Dense state-by-token tables compete with KV caches for GPU memory, while per-request state preparation and kernel launches limit execution efficiency. The Compact Schema Builder addresses the first challenge with compact L1/L2 tables; the GPU Batch Constraint Executor addresses the second with persistent slots and batched mask/update kernels. Their joint storage-and-runtime design enables efficient GPU constraint processing, rather than merely overlapping CPU operations with GPU decoding.

\subsection{Mechanism-Level Comparison with CPU-Based Backends}
\textbf{Per-request CPU-side grammar processing in existing methods:} In the evaluated vLLM integrations, Outlines, XGrammar, and Guidance rely on per-request CPU-side grammar processing, using CPU workers and CPU/GPU overlap to reduce overhead. However, CPU parallelism is limited, and GPU decoding depends on CPU-side operations. When these operations do not finish in time, the GPU must wait, leaving bubbles despite CPU/GPU overlap. These bubbles can become more pronounced in large-batch, multi-schema function-call workloads.
These observations motivate a unified approach to mask generation, state updates, and related per-request constraint processing during post-processing.

\textbf{Shared-table-driven batched GPU execution:}
FACT organizes mask generation and state advancement as batched parallel table lookups on the GPU. Compact L1/L2 tables reduce the memory cost of GPU-resident schemas and are shared by requests using the same schema. Persistent GPU slots retain per-request grammar states, while batched kernels generate masks and update states directly from GPU-resident sampled tokens. State updates reuse the request mappings prepared for masking, reducing repeated metadata preparation and per-request kernel launches. Together, these mechanisms reduce the CPU dependencies and per-request overhead associated with CPU-based constraint processing.

% In the evaluated vLLM integrations, Outlines, XGrammar, and Guidance retain per-request CPU-side grammar processing despite CPU parallelism and CPU/GPU overlap. Fig.~10 shows long CPU state-update calls in Outlines, effective mask-generation overlap but remaining post-processing gaps in XGrammar, and both exposed masking and post-processing gaps in Guidance. These observations motivate jointly optimizing mask generation, grammar-state advancement, and their execution overhead.

\section{Implementation of FACT}
\label{sec:implementation}
We implement FACT on top of vLLM~\cite{vLLM} and a standalone schema-processing package, \texttt{schema\_processor},
with about 9.80K lines of Python/Triton-side code.
  
% The implementation follows the two components in Section~\ref{sec:system-design}: 
FACT uses HuggingFace tokenizers to expose model vocabularies, stores packed artifacts as PyTorch tensors, and implements GPU-side mask and state-update operations with Triton~\cite{huggingface_tokenizers,pytorch,triton}.
In our implementation, the Compact Schema Builder produces compact schema artifacts, and the GPU Batch Constraint Executor applies them within vLLM's decoding loop. We detail the implementation across four aspects: schema preparation, table storage, LLM serving integration, and GPU constraint execution.

\textbf{Schema preparation:} 
FACT converts registered function-call schemas into the table format consumed by the runtime. 
Each schema is first normalized into a stable representation, so semantically identical schemas map to the same schema identifier. 
FACT then compiles the schema into a tokenizer-aware DFA and lowers the dense state-by-token transition table into the L1/L2 format.% described in Section~\ref{sec:compact-schema-builder}. 
The resulting artifacts record token-class maps, legality and next-state tables, initial states, vocabulary sizes, and per-schema offsets. 
This schema preparation is a separate offline stage.
% rather than a separate serving service, 
% so an application can generate or refresh schema artifacts with little change to the LLM serving stack.

\textbf{Table storage:} 
FACT uses regular GPU tensors with offset-based addressing.
The packed pool contains contiguous arrays for L1 entries, L2 legality entries, L2 next-state entries, and metadata such as schema offsets, token-class counts, vocabulary sizes, and initial states. 
This layout keeps schema data compact while still giving GPU kernels simple array accesses. 
The schema tables are immutable during serving, i.e., only per-request DFA states change.

\textbf{LLM serving integration:} 
FACT is embedded in vLLM's GPU model runner.
% rather than placed behind an external request filter.
A constrained request carries a schema identifier in its metadata. 
When vLLM admits the request, FACT resolves this identifier to packed-table offsets and allocates a persistent request slot. 
During each decode iteration, vLLM computes logits as usual, and FACT masks invalid logits before sampling and updates the DFA state after the sampled token is committed. 
This preserves the same OpenAI-compatible API surface used by other structured-output backends~\cite{vllm_structured_outputs,openai_function_calling}.

\textbf{GPU constraint execution:} 
FACT implements two Triton kernels. 
The mask kernel runs over active constrained requests and vocabulary blocks, maps each token through L1, checks L2 legality, and writes $-\infty$ to invalid logits. 
The update kernel runs after sampling, repeats the table lookup for the committed token, and writes the next DFA state back to the request slot. 
Both kernels process multiple requests in one launch, so constraint enforcement becomes batched GPU work.
% rather than request-by-request parser execution.

% Overall, FACT is implemented in about 9.80K lines of Python/Triton-side code for schema processing, compact table construction, GPU runtime management, and vLLM integration hooks, plus about 3.50K lines of scripts and tests.

\vspace{-0.5em}
\section{Evaluation of FACT}
\label{sec:evaluation}

In this section, we first compare FACT to popular baselines on the serving TPS and end-to-end function-call accuracy.
Then, we conduct ablation experiments to show the effectiveness of FACT's compact schema representation and GPU batch execution.
Finally, we evaluate FACT on a larger GPU platform and measure FACT's runtime overhead.

\vspace{-1em}
\subsection{Experimental Setup}
\begin{table}[!h]
    \centering
    \refstepcounter{table}
    \label{tab-config}
    {\footnotesize TABLE~\thetable\par}
    \vspace{0.2em}
    {\normalfont\footnotesize Experimental configurations.\par}
    \vspace{0.35em}
    \scriptsize
    \setlength{\tabcolsep}{3pt}
    \renewcommand{\arraystretch}{1.12}
    \renewcommand{\tabularxcolumn}[1]{m{#1}}
    \begin{tabularx}{\linewidth}{>{\centering\arraybackslash}m{0.22\linewidth}|>{\centering\arraybackslash}X}
        \hline
         & \textbf{Specifications} \\
        \hline
        \textbf{Hardware} &
        \textbf{Main:} 8-core AMD EPYC ``Milan'' CPU, 256~MB L3 cache, 94~GB DRAM, RTX 6000 Ada GPU (48~GB).
        \textbf{Scalability:} dual Xeon Platinum 8558 CPUs (192 threads), 2~TiB DRAM, 4$\times$H20 GPUs (384~GB total). \\
        \hline
        \textbf{Software} &
        Ubuntu 22.04 LTS, NVIDIA driver 550.163.01, CUDA 12.4, vLLM 0.15.0~\cite{vLLM}. \\
        \hline
        \textbf{Workload} &
        BFCL-derived multi-schema function calls.
        CPU backends: 4 mask workers, 64 grammar-init workers;
        XGrammar compiler: 8 threads.
        Grammar cache: XGrammar 512~MiB;
        Guidance native caching;
        Outlines 128-entry LRU. \\
        \hline
        \textbf{Models} &
        \textbf{Serving:} Qwen2.5-7B-Instruct-FP8.
        \textbf{Accuracy:} Qwen2.5-7B-Instruct and Llama~3.1-8B-Instruct.
        \textbf{Scalability:} Llama~3.1-70B-Instruct-FP8, TP=4~\cite{deepspeed_inference}. \\
        \hline
        \textbf{Baselines} &
        XGrammar 0.1.29~\cite{xgrammar},
        LLGuidance 1.3.0~\cite{llguidance},
        Outlines Core 0.2.11~\cite{outlines}. \\
        \hline
        \textbf{Metrics} &
        Completion tokens per second (TPS), P95 latency. \\
        \hline
    \end{tabularx}
    \vspace{-0.8em}
\end{table}

\subsubsection{Dataset}
We use BFCL~\cite{bfcl}, where each example contains a dialogue and a set of candidate functions.
Each candidate is converted into a single-call JSON schema specifying its function name and arguments.
We combine these candidates into a top-level union and use the same converted schemas for all backends.

\subsubsection{Hardware and Software Configuration}
Table~\ref{tab-config} summarizes the experimental configurations.
All systems use the same OpenAI-compatible vLLM serving path, model weights, tokenizer, prompts, schema assignments, and generation budget.
Performance is measured from the client side.

\begin{figure}[t]
    \centering
    \includegraphics[width=\linewidth]{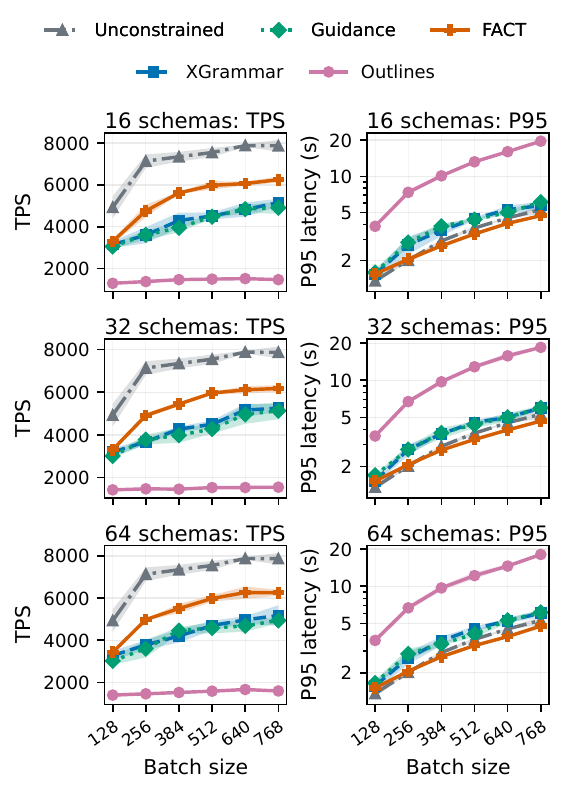}
    \vspace{-0.3em}
    \bodyfigcaption{TPS and P95 latency across batch sizes and schema counts. Shaded bands indicate one standard deviation over five repetitions.}{fig:e2e-serving-performance}
    \vspace{-1.5em}
\end{figure}

\subsection{End-to-End Serving Performance}
\label{sec:eval-e2e-serving-performance}
We evaluate serving TPS and P95 latency on the BFCL-derived function-call schema corpus used in Section~\ref{sec:motivation}. BFCL supplies realistic tool schemas, but we control the serving mix to isolate multi-schema effects: each request is assigned one randomly selected schema, and each batch contains multiple distinct schemas. All systems use Qwen2.5-7B-Instruct with FP8 quantization, batch sizes 128, 256, 384, 512, 640, and 768, schema counts 16, 32, and 64, and five repetitions per measured configuration. We compare FACT with XGrammar, Guidance, Outlines, and an \textit{Unconstrained} reference that serves without constrained decoding.

Fig.~\ref{fig:e2e-serving-performance} shows the TPS and P95 latency of FACT and baselines.
FACT delivers the strongest structured-output serving performance across the large-batch multi-schema sweep, with average TPS improvements of 1.23$\times$, 1.27$\times$, and 3.57$\times$ over XGrammar, Guidance, and Outlines, respectively.
The corresponding P95 latency reductions are 1.26$\times$, 1.28$\times$, and 3.53$\times$.
Compared with Unconstrained, FACT has 25.40\% lower TPS on average, while keeping P95 latency 4.50\% lower across this sweep.
These results show that FACT moves constrained decoding performance close to the unconstrained serving upper bound while preserving strict schema validity.

The performance gain comes from the combination of compact schema tables and batched GPU execution.
XGrammar and Guidance still perform substantial constraint work on the CPU side and should synchronize that work with GPU decoding, which exposes lots of GPU bubbles when many requests and schemas are active.
Outlines uses a DFA-style representation but updates masks through a much less efficient serving path, i.e., request-local host-side mask preparation rather than batched GPU mask/update, so it falls behind at both throughput and tail latency.
FACT instead keeps the reduced L1/L2 transition tables GPU-resident and applies mask generation and DFA-state updates through batched GPU kernels, amortizing launch and memory-access overhead across all active requests.

\begin{figure}[!t]
    \centering
    {\footnotesize\textbf{(a) Table 4: Function-call accuracy}}\\[0.25em]
    \resizebox{0.98\linewidth}{!}{%
        \begingroup
\setlength{\tabcolsep}{2.8pt}
\renewcommand{\arraystretch}{1.08}
\begin{tabular}{crrrr}
\toprule
\multirow{2}{*}{\textbf{Backend}} & \multicolumn{2}{c}{Qwen2.5 7B} & \multicolumn{2}{c}{Llama 3.1 8B} \\
\cmidrule(lr){2-3}\cmidrule(lr){4-5}
& Schema-valid (\%) & GT acc. (\%) & Schema-valid (\%) & GT acc. (\%) \\
\midrule
XGrammar & 100.00 & 73.69 & 100.00 & 60.02 \\
Guidance & 100.00 & 73.41 & 100.00 & 60.02 \\
Outlines & 100.00 & 73.12 & 99.91 & 60.11 \\
FACT & 100.00 & 74.17 & 100.00 & 59.92 \\
\bottomrule
\end{tabular}
\endgroup

    }
    \par\vspace{0.45em}
    {\footnotesize\textbf{(b) Serving robustness}}\\[0.15em]
    \includegraphics[width=0.62\linewidth]{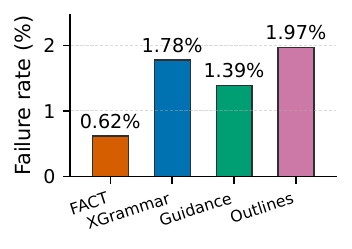}
    \par\vspace{0.15em}
    \bodyfigcaption{End-to-end function-call accuracy and serving robustness. (a) accuracy on BFCL live-multiple requests for Qwen2.5-7B and Llama~3.1-8B.
    (b) aggregated request-level failure rates from the serving sweep in Fig.~\ref{fig:e2e-serving-performance}.}{fig:e2e-accuracy-robustness}
    \vspace{-1.0em}
\end{figure}

At small batch sizes, FACT is closer to XGrammar and Guidance because the CPU can still finish much of the constraint-state advancement and mask preparation before the next GPU decode, leaving only a small exposed GPU bubble to remove.
For example, at batch size 128, FACT improves TPS by only 1.04$\times$ over XGrammar and 1.10$\times$ over Guidance on average, although it already outperforms Outlines by 2.44$\times$.
Outlines is already much slower at this scale because its DFA-mask construction is still applied through a request-local host-side path, so the per-request mask cost is repeatedly exposed instead of being amortized across the active batch.
FACT can also show lower P95 latency than Unconstrained at larger batch sizes.
This happens because Unconstrained generation is free-form and produces longer completed responses in this workload, whereas constrained decoding with FACT reaches valid function-call completions earlier while still using the same serving engine and generation budget.
% At the representative batch size 256 and schema count 64 point, FACT reaches 4.98K successful completion tokens/s with 2.06s P95 latency. This is 1.32$\times$ the throughput of XGrammar and 1.38$\times$ the throughput of Guidance, while reducing P95 latency by 1.28$\times$ and 1.38$\times$, respectively. 
% Compared with Outlines, FACT reaches 3.41$\times$ higher throughput and 3.25$\times$ lower P95 latency at the same point. 
% Across all measured points, FACT reaches up to 4.26$\times$ higher throughput and 4.16$\times$ lower P95 latency than prior constrained-decoding backends.

% \begin{center}
%     \captionof{table}{End-to-end function-call accuracy on BFCL live-multiple requests for Qwen2.5-7B and Llama~3.1-8B, with 1,053 requests per model. Llama uses its chat template and an 8192-token context window. Rates use completed responses; request-level failures are excluded and noted below.}
%     \label{tab:e2e-accuracy}
%     \input{figures/exp/e2e/e2e_accuracy_table}
% \end{center}
% \vspace{-0.35em}

\vspace{-1em}
\subsection{Function Call Serving Accuracy and Robustness}
In this subsection, we evaluate function-call correctness and serving robustness. The accuracy experiment uses the BFCL live-multiple accuracy set with the same BFCL-to-schema conversion as our previous experiments. We evaluate Qwen2.5-7B and Llama~3.1-8B with 1,053 requests per model. 
% Llama~3.1-8B uses its chat template and an 8192-token context window. 
The second model checks that FACT's schema enforcement does not depend on one model's output style or chat template.
This measurement reuses the serving sweep in Fig.~\ref{fig:e2e-serving-performance}.

Panel (a) of Fig.~\ref{fig:e2e-accuracy-robustness} shows the accuracy results on Qwen2.5-7B and Llama~3.1-8B. 
On Qwen2.5-7B, FACT preserves 100.00\% schema-valid outputs and achieves 74.17\% ground-truth accuracy, comparable to prior constrained backends.
On Llama~3.1-8B, FACT allows spaces, tabs, and line breaks around JSON structural separators without changing the GPU executor. This adjustment only relaxes formatting: it does not change string contents, field requirements, value types, or other supported schema constraints. All backends' outputs are checked against the same normalized schema using the same validator. It reaches 59.92\% ground-truth accuracy with 100.00\% schema-valid outputs, matching parser-based backends at 60.02--60.11\%.
Panel (b) of Fig.~\ref{fig:e2e-accuracy-robustness} summarizes request-level failures from the same serving sweep as Fig.~\ref{fig:e2e-serving-performance}. Across all measured FACT configurations, 40,071 of 40,320 requests complete successfully, for an aggregate serving failure rate of 0.62\%. 
Existing structured-output backends vary under the same large-batch multi-schema load: XGrammar fails 1.78\% of requests, Guidance fails 1.39\%, and Outlines fails 1.97\%. 

The accuracy result follows from exact DFA enforcement: the sampler only sees tokens that keep the partial output on a schema-valid path, so FACT's GPU execution path does not change the target constrained language. 
The robustness result is a serving-level measurement: the logged failures are HTTP serving failures, mainly server disconnections and client write errors, rather than schema-validity failures.

\vspace{-0.8em}
\subsection{Diving into FACT's High Throughput}

\begin{figure*}[!t]
    \centering
    \includegraphics[width=0.8\linewidth]{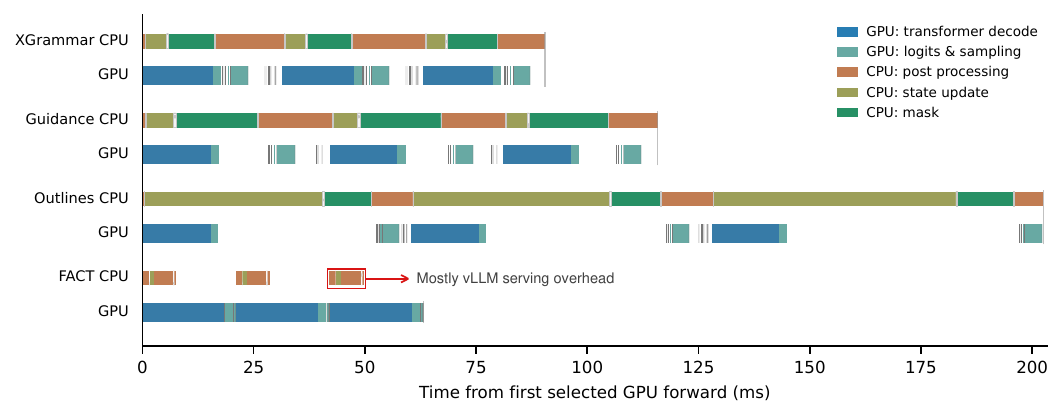}
    \bodyfigcaption{CPU/GPU decode timelines of XGrammar, Guidance, Outlines, and FACT ($B=256$, $S=16$).}{fig:revision-profile}
    \vspace{-2em}
\end{figure*}

% To deeply understand the underlying reasons why FACT has superior performance over the other three baselines, we do a more thorough profiling utilizing ... techniques (explain how we get the detailed timeline.) we find that although three other baselines already implements CPU/GPU overlapping, the bubbles emerges under large batch, multi schema serving. For xgrammar, over 90\% of mask generation can be hidden inside the GPU transformer decode duration, however, the CPU post processing (e.g ...) result bubbles. For guidance, both the masking and CPU post processing result bubbles and for Outlines the state update becomes a huge bottleneck because ... (Outlines implement a huge table lookup in CPU...)

To understand FACT's high throughput, we do a more thorough profiling of the CPU/GPU decode pipelines of FACT, XGrammar, Guidance, and Outlines using NVIDIA Nsight Systems. NVTX annotations identify host-side serving operations, while CUDA API/CUPTI correlations link them to GPU activities, revealing the ordering and overlap of mask preparation, transformer decoding, sampling, and state updates.

Despite CPU/GPU overlap, the baselines retain exposed dependencies that interrupt the decode pipeline. As Fig.~\ref{fig:revision-profile} shows, XGrammar hides mask preparation before logits become available, but  host-side post-processing (e.g., scheduling and metadata preparation) remains between model executions. Guidance additionally exposes a mask-preparation tail after logits are ready. Outlines exhibits particularly long host-side grammar-state updates. FACT instead performs batched masking and state advancement on the GPU and reuses request metadata, leaving mainly vLLM’s standard serving operations on the CPU. This reduces GPU idle gaps and contributes to FACT’s higher throughput.

\vspace{-1.5em}
\subsection{Effectiveness of the Compact Schema Builder}

\begin{figure*}[!t]
    \centering
    \includegraphics[width=0.8\linewidth]{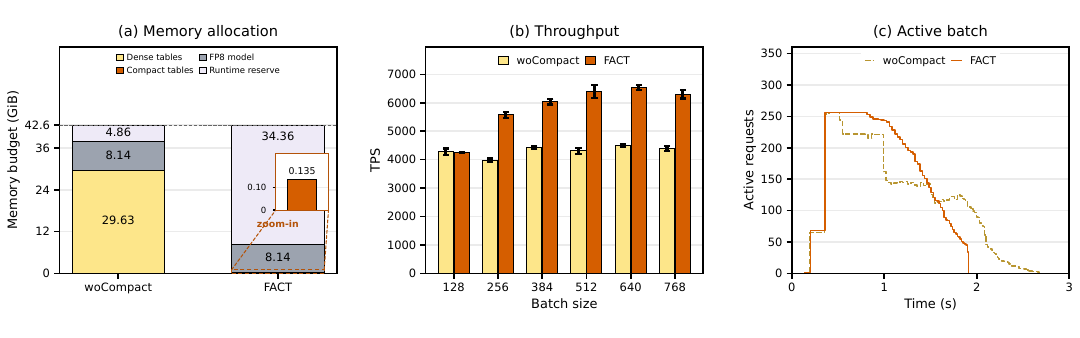}
    % \vspace{1.05em}
\bodyfigcaption{Comparison of FACT and FACT-woCompact at $S=64$: (a) memory allocation; (b) TPS; (c) active decoding requests.}{fig:ablation-two-level}
    \vspace{-2em}
\end{figure*}

In this subsection, we evaluate the Compact Schema Builder with \textbf{FACT-woCompact}. FACT-woCompact disables L1/L2 lowering and stores each schema as a dense $|Q_s| \times |V|$ table, where $|Q_s|$ is the number of DFA states and $|V|$ is the tokenizer vocabulary size. 
% The GPU Batch Constraint Executor remains enabled, 
The variant still batch-executes mask generation and DFA-state updates with the GPU Batch Constraint Executor. 
We report the results at $S=64$ active schemas, and other scenarios show similar results.

Fig.~\ref{fig:ablation-two-level}(a) shows that L1/L2 lowering reduces schema-table storage by 219.18$\times$, from 29.631~GiB to 0.135~GiB, with GPU memory utilization configured at its default value of 0.9. Within the same memory-planning budget, this reduction leaves substantially more space for the KV cache and enables FACT to better accommodate larger batches, as reflected in the throughput results in Fig.~\ref{fig:ablation-two-level}(b). FACT improves median TPS by 35.60\% on average across the evaluated batch sizes. Performance is comparable at $B=128$, while gains range from 36.30\% to 48.62\% at larger batch sizes.

Fig.~\ref{fig:ablation-two-level}(c) shows the number of active decoding requests over time at $B=256$. FACT sustains more active requests during the early decoding phase and completes the batch in 1.934~s, compared with 2.675~s for FACT-woCompact, reducing batch completion time by 27.7\%. These results demonstrate that compact schema storage enables higher decoding concurrency and faster batch completion.

\vspace{-0.5em}
\subsection{Effectiveness of the GPU Batch Constraint Executor}
\label{sec:eval-batch-executor-ablation}

\begin{figure*}[!t]
    \centering
    \includegraphics[width=0.85\linewidth]{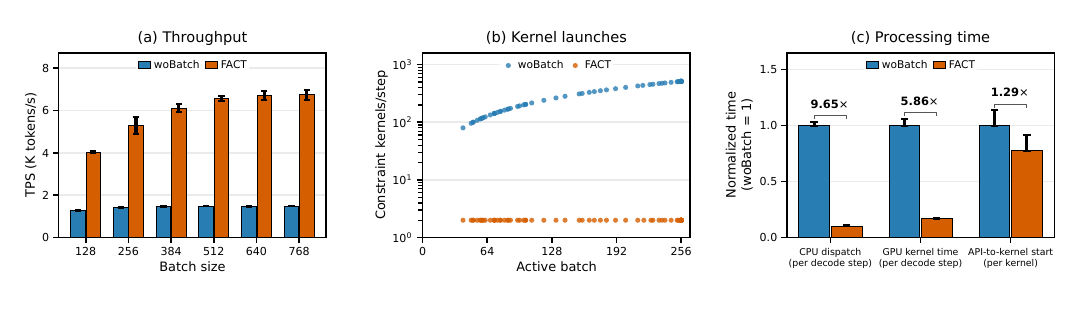}
    \vspace{-1em}
    \bodyfigcaption{FACT vs.\ FACT-woBatch ($S=64$): (a) TPS; (b) kernel launches per decode step; (c) normalized processing time.}{fig:ablation-batch-gpu-constraint-executor}
    \vspace{-2em}
\end{figure*}

In this subsection, we evaluate the GPU Batch Constraint Executor with \textbf{FACT-woBatch}. FACT-woBatch uses the same compact L1/L2 schema tables as FACT, but disables batched request-slot execution. It gathers schema offsets and DFA state into per-request tensors and launches mask/update kernels request by request. 

% Fig.~\ref{fig:ablation-batch-gpu-constraint-executor}(a) shows that FACT achieves 3.16--4.56$\times$ the TPS of FACT-woBatch across the evaluated batch sizes at $S=64$. Fig.~\ref{fig:ablation-batch-gpu-constraint-executor}(b) shows that FACT-woBatch's constraint-kernel count grows linearly with the number of active requests, whereas FACT requires only two kernels per decode step. With 256 active requests, batching reduces the kernel count from 512 to 2.

% Fig.~\ref{fig:ablation-batch-gpu-constraint-executor}(c) explains why fewer kernel launches improve TPS. Processing requests in a batch avoids repeatedly preparing and launching kernels for individual requests, reducing median CPU dispatch and GPU kernel costs by  9.65$\times$ and 5.86$\times$, respectively. This reduces the time spent enforcing constraints at each decode step, allowing FACT to generate more tokens per second.

Fig.~\ref{fig:ablation-batch-gpu-constraint-executor}(a) shows that FACT achieves 3.16--4.56$\times$ the TPS of FACT-woBatch across the evaluated batch sizes at $S=64$. To explain these gains, Fig.~\ref{fig:ablation-batch-gpu-constraint-executor}(b) compares the number of constraint-kernel launches per decode step. FACT-woBatch launches kernels separately for each request, so its kernel count grows linearly with the active batch size. FACT instead uses only two kernels per step, reducing the count from 512 to 2 with 256 active requests.

By replacing repeated per-request operations with batched execution, FACT reduces median CPU dispatch and GPU constraint-kernel costs by factors of 9.65$\times$ and 5.86$\times$, respectively, as shown in Fig.~\ref{fig:ablation-batch-gpu-constraint-executor}(c). In comparison, the interval from a CUDA API call to the corresponding GPU kernel start decreases by only 1.29$\times$. Thus, the main benefit comes from preparing and launching far fewer kernels, rather than making each individual launch much faster. This reduces constraint-processing time per decode step and improves TPS.

\begin{figure}[!t]
    \centering
    \includegraphics[height=0.382\textheight]{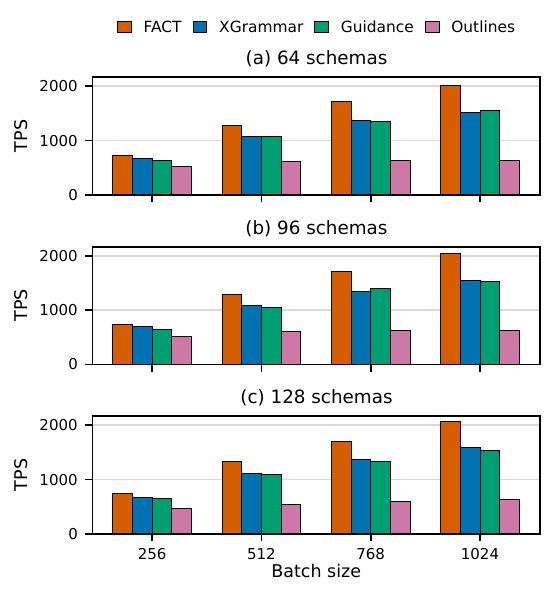}
    \vspace{2em}
    \bodyfigcaption{The TPS of FACT and baselines serving Llama-3.1-70B-Instruct-FP8 on four NVIDIA H20 GPUs with tensor parallelism of four, across different batch sizes and active schema counts.}{fig:h20-large-model-scalability}
    % Large-model scalability on 4 H20 GPUs. 
    % All constrained-decoding systems serve Llama~3.1-70B-Instruct-FP8 with tensor parallelism 4 and the same BFCL-derived multi-schema function-call workload. 
    % Panels report completion-token throughput for 64, 96, and 128 active schemas under the same generation budget.}
    \vspace{-1.5em}
\end{figure}

% Moreover, we observe that the failure counts follow the same pattern as the end-to-end sweep. As statistics, FACT-woBatch fails 572 of 40,320 requests, while FACT fails 440. Both variants use L1/L2 tables, so this ablation isolates executor behavior: the throughput gap comes from batched per-request state execution rather than memory reduction.

\vspace{-1em}
\subsection{Serving Performance under the Larger-scale Setup}
\label{sec:eval-large-model-scalability}

To evaluate FACT's scalability beyond the single-GPU setting, we run a large-model experiment on a platform with 4 NVIDIA H20 GPUs using Llama~3.1-70B-Instruct-FP8 with tensor parallelism. 
The sweep uses the same BFCL-derived schemas and client-side methodology as Section~\ref{sec:eval-e2e-serving-performance}, with scaled batch sizes and schema counts.

% Fig.~\ref{fig:h20-large-model-scalability} shows that FACT preserves its TPS advantage in this large setting. 
% Across all testing cases, FACT increases TPS by 21.30\%, 23.80\%, and 142.40\% over XGrammar, Guidance, and Outlines, respectively.
% FACT also reduces P95 latency by 11.10\%, 9.30\%, and 54.30\% compared with XGrammar, Guidance, and Outlines, respectively.
% At $B=1024$, FACT reaches 2.02K, 2.03K, and 2.06K completion tokens/s for 64, 96, and 128 active schemas, respectively, while XGrammar and Guidance stay around 1.51--1.59K completion tokens/s and Outlines saturates around 0.63K tokens/s.

% The H20 experiment stresses a different resource balance from the RTX 6000 Ada experiments. Llama~3.1-70B-Instruct-FP8 occupies a much larger fraction of GPU memory, while many concurrent requests and active schemas still share the backend. FACT's compact schema tables reduce memory pressure, and its batched executor avoids request-local CPU/GPU launch overhead.

As shown in Fig.~\ref{fig:h20-large-model-scalability}, FACT improves TPS across all testing cases, with average increases of 1.21$\times$, 1.24$\times$, and 2.42$\times$ over XGrammar, Guidance, and Outlines, respectively.
The results show similar gains over XGrammar and Guidance to Section~\ref{sec:eval-e2e-serving-performance}'s results.
Moreover, the gain over Outlines is smaller than the 3.57$\times$ in Section~\ref{sec:eval-e2e-serving-performance}. This is because the Llama~3.1-70B tensor-parallel model's forward pass occupies a larger fraction of each decode step and reduces the relative share of constraint-backend overhead.
Nevertheless, Outlines still saturates much earlier than FACT, while FACT's throughput is stable from 64 to 128 active schemas, indicating that schema diversity does not dominate once compact tables and batched execution are used.
The above results demonstrate that FACT's advantage scales to larger experimental configurations with a larger LLM, batch sizes, schemas and multiple GPUs.

% The horizontal comparison shows that FACT's advantage is not limited to a small-model single-GPU configuration.
% Compared with the RTX 6000 Ada sweep in Section~\ref{sec:eval-e2e-serving-performance}, 
% where FACT improves average TPS by 1.23$\times$, 1.27$\times$, and 3.57$\times$ over XGrammar, Guidance, and Outlines, respectively, 
% the 4-H20 large-model sweep shows similar gains over XGrammar and Guidance at 1.21$\times$ and 1.24$\times$.
% This indicates that FACT remains robust across both small-model single-GPU and large-model multi-GPU serving scales.
% The gain over Outlines is smaller in relative terms, 2.42$\times$ versus 3.57$\times$, because the Llama~3.1-70B tensor-parallel model forward pass occupies a larger fraction of each decode step and reduces the relative share of constraint-backend overhead.
% Nevertheless, Outlines still saturates much earlier than FACT, while FACT's throughput is stable from 64 to 128 active schemas, indicating that schema diversity does not dominate once compact tables and batched execution are used.

\vspace{-1.8em}
\subsection{Overhead of FACT}

% Relative to unconstrained decoding, FACT adds schema-id resolution, request-slot management, per-step masking, and DFA-state updates. During serving, FACT reaches 0.67--0.79$\times$ the completion throughput of unconstrained decoding across Fig.~\ref{fig:e2e-serving-performance}, while P95 latency remains within 0.87--1.14$\times$. At $B=256,S=64$, FACT reaches 4.98K tokens/s and 2.06s P95 latency, versus 7.13K tokens/s and 2.01s for unconstrained decoding. The remaining overhead comes from GPU table reads, batched mask/update kernels, and request-to-slot bookkeeping.

The overhead of FACT comes from two sources: the offline Compact Schema Builder and the online GPU Batch Constraint Executor.
The builder is invoked before serving to compile registered schemas and construct compact L1/L2 tables.
The executor is invoked during every decode step to maintain request slots, generate valid-token masks, and update DFA states after sampling.

For the offline builder, the time overhead scales with the number of registered schemas and, for each schema, the size of the DFA and the tokenizer-trie search needed to group vocabulary tokens into token classes.
In the full BFCL-derived schema corpus used in our experiments, the builder processes 273 unique schemas with eight CPU workers; the largest schema has 2,108 DFA states, 1,135 token classes, 29,783 visited trie edges, and 36,422 token-signature lookups during table lowering.
At this full-corpus scale, the builder spends 6.63 s on schema-to-DFA table generation, 29.78 s on L1/L2 table lowering, and 3.86 s on packed-pool generation.
The per-schema table-lowering time averages 739.96 ms and reaches 1.89 s in the largest case. 
% For the space overhead, the final packed schema pool occupies 342.94 MiB of GPU memory.
% The time overhead of the offline builder scales with the total explored tokenizer-trie transitions of all schemas, 
% In our evaluated corpus, the average DFA-state count is 399.50 and the average token-class count is 406.60 per schema.
% Therefore, the per-schema table-lowering time averages 739.96 ms and reaches 1.89 s in the largest case.}
Because these tables are built once for a registered schema corpus and reused by the online serving requests, this one-time cost is acceptable compared with the lifetime of a long-running function-call service. 
% This evaluation assumes preregistered schemas and does not measure the overhead of frequent schema arrivals or updates during serving.
The space overhead scales with the total number of L1 token-class entries and L2 state-class entries across registered schemas; in the largest evaluated corpus, the final packed schema pool occupies 342.94 MiB of GPU memory. As schema counts and request concurrency grow, KV-cache demand may necessitate multi-GPU serving, while compact schema tables are expected to consume substantially less memory than the KV cache.

For the online executor, the overhead per decode step consists of three parts: building the request-slot context, running the batched mask kernel, and running the batched state-update kernel.
All of them are issued as batched GPU work rather than request-by-request launches.
% From profiling FACT's executor at the largest scale with about 141 active constrained requests per decode step,
In our evaluations,
these three parts take up to 0.12 ms, 0.21 ms, and 0.03 ms, respectively.
Together, they add up to 0.36 ms per decode step, which is 2.35\% of our average model-only decode step latency of 15.35 ms measured in Fig.~\ref{fig:obs1-bubbles}(b). Thus, the online executor overhead is negligible.

\section{Conclusion}

In this paper, we propose FACT, 
% FACT is 
a GPU-oriented constrained decoding system for strict function-call serving, to improve Tokens Per Second (TPS) under large-batch multi-schema serving.
FACT's Compact Schema Builder precompiles registered function-call schemas into two-level L1/L2 tokenizer-aware DFA tables to reduce GPU memory pressure. 
FACT's GPU Batch Constraint Executor enforces those tables with batched mask and state-update kernels under continuous batching, reducing per-request kernel-launch overhead.
Based on BFCL-derived multi-schema workloads, evaluation results show that FACT increases TPS by 2.02$\times$ on average compared to state-of-the-art constraint decoding backends, 
% improves constrained-decoding throughput and tail latency over existing structured-output backends 
while preserving 100.00\% schema validity. 
% The results show that compact schema tables and batched per-request constraint execution should be first-class parts of high-throughput LLM serving.

% \clearpage
\bibliographystyle{IEEEtran}
\bibliography{references}

@article{xgrammar,
  title     = {{XGrammar}: Flexible and Efficient Structured Generation Engine for Large Language Models},
  author    = {Dong, Yixin and Ruan, Charlie F. and Cai, Yaxing and Lai, Ruihang and Xu, Ziyi and Zhao, Yilong and Chen, Tianqi},
  journal   = {Proceedings of Machine Learning and Systems},
  volume    = {7},
  numpages  = {18},
  year      = {2025},
  url       = {https://proceedings.mlsys.org/paper_files/paper/2025/hash/5c20ca4b0b20b0bd2f1d839dc605e70f-Abstract-Conference.html}
}

@inproceedings{xgrammar2,
  title     = {{XGrammar-2}: Dynamic and Efficient Structured Generation Engine for Agentic {LLM}s},
  author    = {Li, Linzhang and Dong, Yixin and Wang, Guanjie and Xu, Ziyi and Jiang, Alexander and Chen, Tianqi},
  booktitle = {Proceedings of the ACM Conference on AI and Agentic Systems},
  pages     = {1009--1022},
  numpages  = {14},
  year      = {2026},
  publisher = {ACM},
  address   = {San Jose, CA, USA},
  doi       = {10.1145/3786335.3813124},
  url       = {https://doi.org/10.1145/3786335.3813124}
}

@misc{outlines,
  title        = {{Outlines}: Structured Text Generation},
  author       = {{Outlines Developers}},
  year         = {2026},
  howpublished = {Online},
  url          = {https://github.com/dottxt-ai/outlines},
  note         = {Accessed: 2026-06-18}
}

@inproceedings{vLLM,
  title     = {Efficient Memory Management for Large Language Model Serving with {PagedAttention}},
  author    = {Kwon, Woosuk and Li, Zhuohan and Zhuang, Siyuan and Sheng, Ying and Zheng, Lianmin and Yu, Cody Hao and Gonzalez, Joseph E. and Zhang, Hao and Stoica, Ion},
  booktitle = {Proceedings of the 29th ACM Symposium on Operating Systems Principles},
  pages     = {611--626},
  year      = {2023},
  publisher = {ACM},
  address   = {Koblenz, Germany},
  doi       = {10.1145/3600006.3613165},
  url       = {https://doi.org/10.1145/3600006.3613165}
}

@inproceedings{yao2022react,
  title={{ReAct}: Synergizing Reasoning and Acting in Language Models},
  author={Yao, Shunyu and Zhao, Jeffrey and Yu, Dian and Du, Nan and Shafran, Izhak and Narasimhan, Karthik R and Cao, Yuan},
  booktitle={Proceedings of the Eleventh International Conference on Learning Representations},
  numpages={33},
  year={2023},
  publisher={OpenReview.net},
  address={Kigali, Rwanda},
  url={https://openreview.net/forum?id=WE_vluYUL-X}
}

@article{wang2024survey,
  title={A survey on large language model based autonomous agents},
  author={Wang, Lei and Ma, Chen and Feng, Xueyang and Zhang, Zeyu and Yang, Hao and Zhang, Jingsen and Chen, Zhiyuan and Tang, Jiakai and Chen, Xu and Lin, Yankai and Zhao, Wayne Xin and Wei, Zhewei and Wen, Jirong},
  journal={Frontiers of Computer Science},
  volume={18},
  number={6},
  pages={186345},
  year={2024},
  publisher={Springer},
  doi={10.1007/s11704-024-40231-1},
  url={https://doi.org/10.1007/s11704-024-40231-1}
}

@article{patil2024gorilla,
  title={{Gorilla}: Large Language Model Connected with Massive {API}s},
  author={Patil, Shishir G. and Zhang, Tianjun and Wang, Xin and Gonzalez, Joseph E.},
  journal={Advances in Neural Information Processing Systems},
  volume={37},
  pages={126544--126565},
  year={2024},
  publisher={Curran Associates, Inc.},
  doi={10.52202/079017-4020},
  url={https://doi.org/10.52202/079017-4020}
}

@misc{openai_structured_outputs,
  title        = {Structured model outputs},
  author       = {{OpenAI}},
  year         = {2024},
  howpublished = {Online},
  url          = {https://developers.openai.com/api/docs/guides/structured-outputs},
  note         = {OpenAI API documentation. Accessed: 2026-04-09}
}

@misc{openai_function_calling,
  title        = {Function calling},
  author       = {{OpenAI}},
  year         = {2025},
  howpublished = {Online},
  url          = {https://developers.openai.com/api/docs/guides/function-calling},
  note         = {OpenAI API documentation. Accessed: 2026-04-09}
}

@misc{openai_help_function_calling,
  title        = {Function Calling in the {OpenAI} {API}},
  author       = {{OpenAI}},
  year         = {2025},
  howpublished = {Online},
  url          = {https://help.openai.com/en/articles/8555517-function-calling-in-the-openai-api},
  note         = {OpenAI Help Center. Accessed: 2026-06-29}
}

@misc{anthropic_strict_tool_use,
  title        = {Strict tool use},
  author       = {{Anthropic}},
  year         = {2026},
  howpublished = {Online},
  url          = {https://platform.claude.com/docs/en/agents-and-tools/tool-use/strict-tool-use},
  note         = {Anthropic documentation. Accessed: 2026-06-29}
}

@misc{vllm_structured_outputs,
  title        = {Structured Outputs --- vLLM Documentation},
  author       = {{vLLM Project}},
  year         = {2026},
  howpublished = {Online},
  url          = {https://docs.vllm.ai/en/latest/features/structured_outputs/},
  note         = {Accessed: 2026-04-09}
}

@inproceedings{bfcl,
  title     = {The Berkeley Function Calling Leaderboard (BFCL): From Tool Use to Agentic Evaluation of Large Language Models},
  author    = {Patil, Shishir G. and Mao, Huanzhi and Yan, Fanjia and Ji, Charlie Cheng-Jie and Suresh, Vishnu and Stoica, Ion and Gonzalez, Joseph E.},
  booktitle = {Proceedings of the 42nd International Conference on Machine Learning},
  series    = {Proceedings of Machine Learning Research},
  volume    = {267},
  pages     = {48371--48392},
  year      = {2025},
  publisher = {PMLR},
  address   = {Vancouver, Canada},
  url       = {https://proceedings.mlr.press/v267/patil25a.html},
  note      = {Accessed: 2026-04-09}
}

@inproceedings{sglang,
  title     = {{SGLang}: Efficient Execution of Structured Language Model Programs},
  author    = {Zheng, Lianmin and Yin, Liangsheng and Xie, Zhiqiang and Sun, Chuyue and Huang, Jeff and Yu, Cody Hao and Cao, Shiyi and Kozyrakis, Christos and Stoica, Ion and Gonzalez, Joseph E. and Barrett, Clark W. and Sheng, Ying},
  booktitle = {Advances in Neural Information Processing Systems},
  volume    = {37},
  pages     = {62557--62583},
  year      = {2024},
  publisher = {Curran Associates, Inc.},
  address   = {Vancouver, Canada},
  doi       = {10.52202/079017-2000},
  url       = {https://doi.org/10.52202/079017-2000}
}

@misc{vllm_tool_calling,
  title        = {Tool Calling},
  author       = {{vLLM Project}},
  year         = {2026},
  howpublished = {Online},
  url          = {https://docs.vllm.ai/en/latest/features/tool_calling/},
  note         = {Accessed: 2026-04-27}
}

@misc{vllm_structured_outputs_082,
  title        = {Structured Outputs},
  author       = {{vLLM Project}},
  year         = {2025},
  howpublished = {Online},
  url          = {https://docs.vllm.ai/en/v0.8.2/features/structured_outputs.html},
  note         = {Accessed: 2026-04-27}
}

@misc{efficient_guided_generation,
  title         = {Efficient Guided Generation for Large Language Models},
  author        = {Willard, Brandon T. and Louf, R{\'e}mi},
  year          = {2023},
  howpublished  = {arXiv preprint arXiv:2307.09702},
  eprint        = {2307.09702},
  archivePrefix = {arXiv},
  primaryClass  = {cs.CL},
  url           = {https://arxiv.org/abs/2307.09702}
}

@misc{lm_format_enforcer,
  title        = {{LM Format Enforcer}: Enforce the Output Format of a Language Model},
  author       = {Gat, Noam},
  year         = {2026},
  howpublished = {Online},
  url          = {https://github.com/noamgat/lm-format-enforcer},
  note         = {Accessed: 2026-04-27}
}

@misc{llguidance,
  title        = {{LLGuidance}: Super-fast Structured Outputs},
  author       = {{Guidance AI}},
  year         = {2026},
  howpublished = {Online},
  url          = {https://github.com/guidance-ai/llguidance},
  note         = {Accessed: 2026-04-27}
}

@techreport{json_schema_2020_12,
  title       = {{JSON Schema}: A Media Type for Describing JSON Documents},
  author      = {Wright, Austin and Andrews, Henry and Hutton, Ben and Dennis, Greg},
  institution = {JSON Schema},
  year        = {2020},
  url         = {https://json-schema.org/draft/2020-12/json-schema-core.html}
}

@misc{typechat,
  title        = {{TypeChat}: TypeScript and AI with Natural Language},
  author       = {{Microsoft}},
  year         = {2026},
  howpublished = {Online},
  url          = {https://github.com/microsoft/TypeChat},
  note         = {Accessed: 2026-04-27}
}

@inproceedings{pre3,
  title     = {{Pre$^3$}: Enabling Deterministic Pushdown Automata for Faster Structured {LLM} Generation},
  author    = {Chen, Junyi and Bai, Shihao and Wang, Zaijun and Wu, Siyu and Du, Chuheng and Yang, Hailong and Gong, Ruihao and Liu, Shengzhong and Wu, Fan and Chen, Guihai},
  booktitle = {Proceedings of the 63rd Annual Meeting of the Association for Computational Linguistics (Volume 1: Long Papers)},
  pages     = {11253--11267},
  year      = {2025},
  publisher = {Association for Computational Linguistics},
  address   = {Vienna, Austria},
  doi       = {10.18653/v1/2025.acl-long.551},
  url       = {https://aclanthology.org/2025.acl-long.551/}
}

@inproceedings{toolformer,
  title     = {Toolformer: Language Models Can Teach Themselves to Use Tools},
  author    = {Schick, Timo and Dwivedi-Yu, Jane and Dessi, Roberto and Raileanu, Roberta and Lomeli, Maria and Hambro, Eric and Zettlemoyer, Luke and Cancedda, Nicola and Scialom, Thomas},
  booktitle = {Advances in Neural Information Processing Systems},
  volume    = {36},
  pages     = {68539--68551},
  year      = {2023},
  publisher = {Curran Associates, Inc.},
  address   = {New Orleans, LA, USA},
  url       = {https://proceedings.neurips.cc/paper/2023/hash/d842425e4bf79ba039352da0f658a906-Abstract-Conference.html}
}

@inproceedings{api_bank,
  title     = {{API}-Bank: A Comprehensive Benchmark for Tool-Augmented {LLM}s},
  author    = {Li, Minghao and Zhao, Yingxiu and Yu, Bowen and Song, Feifan and Li, Hangyu and Yu, Haiyang and Li, Zhoujun and Huang, Fei and Li, Yongbin},
  booktitle = {Proceedings of the 2023 Conference on Empirical Methods in Natural Language Processing},
  pages     = {3102--3116},
  year      = {2023},
  publisher = {Association for Computational Linguistics},
  address   = {Singapore},
  doi       = {10.18653/v1/2023.emnlp-main.187},
  url       = {https://aclanthology.org/2023.emnlp-main.187/}
}

@inproceedings{toollm,
  title     = {{ToolLLM}: Facilitating Large Language Models to Master 16000+ Real-world {API}s},
  author    = {Qin, Yujia and Liang, Shihao and Ye, Yining and Zhu, Kunlun and Yan, Lan and Lu, Yaxi and Lin, Yankai and Cong, Xin and Tang, Xiangru and Qian, Bill and Zhao, Sihan and Hong, Lauren and Tian, Runchu and Xie, Ruobing and Zhou, Jie and Gerstein, Mark and Li, Dahai and Liu, Zhiyuan and Sun, Maosong},
  booktitle = {Proceedings of the Twelfth International Conference on Learning Representations},
  volume    = {2024},
  pages     = {9695--9717},
  year      = {2024},
  publisher = {OpenReview.net},
  address   = {Vienna, Austria},
  url       = {https://proceedings.iclr.cc/paper_files/paper/2024/hash/28e50ee5b72e90b50e7196fde8ea260e-Abstract-Conference.html}
}

@inproceedings{reflexion,
  title     = {Reflexion: Language Agents with Verbal Reinforcement Learning},
  author    = {Shinn, Noah and Cassano, Federico and Gopinath, Ashwin and Narasimhan, Karthik and Yao, Shunyu},
  booktitle = {Advances in Neural Information Processing Systems},
  volume    = {36},
  pages     = {8634--8652},
  year      = {2023},
  publisher = {Curran Associates, Inc.},
  address   = {New Orleans, LA, USA},
  url       = {https://papers.nips.cc/paper_files/paper/2023/hash/1b44b878bb782e6954cd888628510e90-Abstract-Conference.html}
}

@inproceedings{orca,
  title     = {Orca: A Distributed Serving System for Transformer-Based Generative Models},
  author    = {Yu, Gyeong-In and Jeong, Joo Seong and Kim, Geon-Woo and Kim, Soojeong and Chun, Byung-Gon},
  booktitle = {16th USENIX Symposium on Operating Systems Design and Implementation},
  pages     = {521--538},
  year      = {2022},
  publisher = {USENIX Association},
  address   = {Carlsbad, CA, USA},
  url       = {https://www.usenix.org/conference/osdi22/presentation/yu}
}

@inproceedings{flexgen,
  title     = {FlexGen: High-Throughput Generative Inference of Large Language Models with a Single {GPU}},
  author    = {Sheng, Ying and Zheng, Lianmin and Yuan, Binhang and Li, Zhuohan and Ryabinin, Max and Chen, Beidi and Liang, Percy and Re, Christopher and Stoica, Ion and Zhang, Ce},
  booktitle = {Proceedings of the 40th International Conference on Machine Learning},
  series    = {Proceedings of Machine Learning Research},
  volume    = {202},
  pages     = {31094--31116},
  year      = {2023},
  publisher = {PMLR},
  address   = {Honolulu, HI, USA},
  url       = {https://proceedings.mlr.press/v202/sheng23a.html}
}

@inproceedings{sarathi,
  title     = {Taming {Throughput-Latency} Tradeoff in {LLM} Inference with {Sarathi-Serve}},
  author    = {Agrawal, Amey and Kedia, Nitin and Panwar, Ashish and Mohan, Jayashree and Kwatra, Nipun and Gulavani, Bhargav S. and Tumanov, Alexey and Ramjee, Ramachandran},
  booktitle = {18th USENIX Symposium on Operating Systems Design and Implementation (OSDI 24)},
  pages     = {117--134},
  year      = {2024},
  publisher = {USENIX Association},
  address   = {Santa Clara, CA},
  url       = {https://www.usenix.org/conference/osdi24/presentation/agrawal},
  isbn      = {978-1-939133-40-3}
}

@inproceedings{distserve,
  title     = {{DistServe}: Disaggregating Prefill and Decoding for Goodput-optimized Large Language Model Serving},
  author    = {Zhong, Yinmin and Liu, Shengyu and Chen, Junda and Hu, Jianbo and Zhu, Yibo and Liu, Xuanzhe and Jin, Xin and Zhang, Hao},
  booktitle = {18th USENIX Symposium on Operating Systems Design and Implementation (OSDI 24)},
  pages     = {193--210},
  year      = {2024},
  publisher = {USENIX Association},
  address   = {Santa Clara, CA},
  url       = {https://www.usenix.org/conference/osdi24/presentation/zhong-yinmin},
  isbn      = {978-1-939133-40-3}
}

@misc{deepspeed_inference,
  title         = {{DeepSpeed Inference}: Enabling Efficient Inference of Transformer Models at Unprecedented Scale},
  author        = {Aminabadi, Reza Yazdani and Rajbhandari, Samyam and Zhang, Minjia and Awan, Ammar Ahmad and Li, Cheng and Li, Du and Zheng, Elton and Rasley, Jeff and Smith, Shaden and Ruwase, Olatunji and He, Yuxiong},
  howpublished  = {arXiv preprint arXiv:2207.00032},
  year          = {2022},
  eprint        = {2207.00032},
  archivePrefix = {arXiv},
  url           = {https://arxiv.org/abs/2207.00032}
}

@inproceedings{alpaserve,
  title     = {{AlpaServe}: Statistical Multiplexing with Model Parallelism for Deep Learning Serving},
  author    = {Li, Zhuohan and Zheng, Lianmin and Zhong, Yinmin and Liu, Vincent and Sheng, Ying and Jin, Xin and Huang, Yanping and Chen, Zhifeng and Zhang, Hao and Gonzalez, Joseph E. and Stoica, Ion},
  booktitle = {17th USENIX Symposium on Operating Systems Design and Implementation},
  pages     = {663--679},
  year      = {2023},
  publisher = {USENIX Association},
  address   = {Boston, MA, USA},
  url       = {https://www.usenix.org/conference/osdi23/presentation/li-zhouhan}
}

@inproceedings{flashattention,
  title     = {{FlashAttention}: Fast and Memory-Efficient Exact Attention with {IO}-Awareness},
  author    = {Dao, Tri and Fu, Dan and Ermon, Stefano and Rudra, Atri and Re, Christopher},
  booktitle = {Advances in Neural Information Processing Systems},
  volume    = {35},
  pages     = {16344--16359},
  year      = {2022},
  publisher = {Curran Associates, Inc.},
  address   = {New Orleans, LA, USA},
  url       = {https://proceedings.neurips.cc/paper_files/paper/2022/hash/67d57c32e20fd0a7a302cb81d36e40d5-Abstract.html}
}

@inproceedings{speculative_decoding,
  title     = {Fast Inference from Transformers via Speculative Decoding},
  author    = {Leviathan, Yaniv and Kalman, Matan and Matias, Yossi},
  booktitle = {Proceedings of the 40th International Conference on Machine Learning},
  series    = {Proceedings of Machine Learning Research},
  volume    = {202},
  pages     = {19274--19286},
  year      = {2023},
  publisher = {PMLR},
  address   = {Honolulu, HI, USA},
  url       = {https://proceedings.mlr.press/v202/leviathan23a.html}
}

@inproceedings{specinfer,
  title     = {{SpecInfer}: Accelerating Large Language Model Serving with Tree-based Speculative Inference and Verification},
  author    = {Miao, Xupeng and Oliaro, Gabriele and Zhang, Zhihao and Cheng, Xinhao and Wang, Zeyu and Zhang, Zhengxin and Wong, Rae Ying Yee and Zhu, Alan and Yang, Lijie and Shi, Xiaoxiang and Shi, Chunan and Chen, Zhuoming and Arfeen, Daiyaan and Abhyankar, Reyna and Jia, Zhihao},
  booktitle = {Proceedings of the 29th ACM International Conference on Architectural Support for Programming Languages and Operating Systems},
  pages     = {932--949},
  year      = {2024},
  publisher = {ACM},
  address   = {La Jolla, CA, USA},
  doi       = {10.1145/3620666.3651335},
  url       = {https://doi.org/10.1145/3620666.3651335}
}

@inproceedings{picard,
  title     = {{PICARD}: Parsing Incrementally for Constrained Auto-Regressive Decoding from Language Models},
  author    = {Scholak, Torsten and Schucher, Nathan and Bahdanau, Dzmitry},
  booktitle = {Proceedings of the 2021 Conference on Empirical Methods in Natural Language Processing},
  pages     = {9895--9901},
  year      = {2021},
  publisher = {Association for Computational Linguistics},
  address   = {Punta Cana, Dominican Republic},
  doi       = {10.18653/v1/2021.emnlp-main.779},
  url       = {https://aclanthology.org/2021.emnlp-main.779/}
}

@inproceedings{synchromesh,
  title     = {Synchromesh: Reliable Code Generation from Pre-trained Language Models},
  author    = {Poesia, Gabriel and Polozov, Alex and Le, Vu and Tiwari, Ashish and Soares, Gustavo and Meek, Chris and Gulwani, Sumit},
  booktitle = {Proceedings of the Tenth International Conference on Learning Representations},
  numpages  = {19},
  year      = {2022},
  publisher = {OpenReview.net},
  address   = {Virtual event},
  url       = {https://openreview.net/forum?id=KmtVD97J43e}
}

@inproceedings{grammar_constrained_decoding,
  title     = {Grammar-Constrained Decoding for Structured {NLP} Tasks without Finetuning},
  author    = {Geng, Saibo and Josifoski, Martin and Peyrard, Maxime and West, Robert},
  booktitle = {Proceedings of the 2023 Conference on Empirical Methods in Natural Language Processing},
  pages     = {10932--10952},
  year      = {2023},
  publisher = {Association for Computational Linguistics},
  address   = {Singapore},
  doi       = {10.18653/v1/2023.emnlp-main.674},
  url       = {https://aclanthology.org/2023.emnlp-main.674/}
}

@inproceedings{neurologic_decoding,
  title     = {{NeuroLogic} Decoding: (Un)supervised Neural Text Generation with Predicate Logic Constraints},
  author    = {Lu, Ximing and West, Peter and Zellers, Rowan and Le Bras, Ronan and Bhagavatula, Chandra and Choi, Yejin},
  booktitle = {Proceedings of the 2021 Conference of the North American Chapter of the Association for Computational Linguistics: Human Language Technologies},
  pages     = {4288--4299},
  year      = {2021},
  publisher = {Association for Computational Linguistics},
  address   = {Online},
  doi       = {10.18653/v1/2021.naacl-main.339},
  url       = {https://aclanthology.org/2021.naacl-main.339/}
}

@inproceedings{post2018fast,
  title     = {Fast Lexically Constrained Decoding with Dynamic Beam Allocation for Neural Machine Translation},
  author    = {Post, Matt and Vilar, David},
  booktitle = {Proceedings of the 2018 Conference of the North American Chapter of the Association for Computational Linguistics: Human Language Technologies},
  pages     = {1314--1324},
  year      = {2018},
  publisher = {Association for Computational Linguistics},
  address   = {New Orleans, LA, USA},
  url       = {https://aclanthology.org/N18-1119/}
}

@book{hopcroft_automata,
  title     = {Introduction to Automata Theory, Languages, and Computation},
  author    = {Hopcroft, John E. and Motwani, Rajeev and Ullman, Jeffrey D.},
  edition   = {3},
  publisher = {Pearson},
  address   = {Boston, MA, USA},
  year      = {2006},
  isbn      = {9780321455369},
  url       = {https://openlibrary.org/isbn/9780321455369}
}

@book{aho_compilers,
  title     = {Compilers: Principles, Techniques, and Tools},
  author    = {Aho, Alfred V. and Lam, Monica S. and Sethi, Ravi and Ullman, Jeffrey D.},
  edition   = {2},
  publisher = {Addison-Wesley},
  address   = {Boston, MA, USA},
  year      = {2006},
  isbn      = {9780321486813},
  url       = {https://openlibrary.org/isbn/9780321486813}
}

@techreport{rfc8259,
  title       = {The JavaScript Object Notation ({JSON}) Data Interchange Format},
  author      = {Bray, Tim},
  institution = {Internet Engineering Task Force},
  type        = {RFC},
  number      = {8259},
  year        = {2017},
  url         = {https://www.rfc-editor.org/info/rfc8259}
}

@inproceedings{pytorch,
  title     = {{PyTorch}: An Imperative Style, High-Performance Deep Learning Library},
  author    = {Paszke, Adam and Gross, Sam and Massa, Francisco and Lerer, Adam and Bradbury, James and Chanan, Gregory and Killeen, Trevor and Lin, Zeming and Gimelshein, Natalia and Antiga, Luca and Desmaison, Alban and Kopf, Andreas and Yang, Edward and DeVito, Zachary and Raison, Martin and Tejani, Alykhan and Chilamkurthy, Sasank and Steiner, Benoit and Fang, Lu and Bai, Junjie and Chintala, Soumith},
  booktitle = {Advances in Neural Information Processing Systems},
  volume    = {32},
  pages     = {8024--8035},
  year      = {2019},
  publisher = {Curran Associates, Inc.},
  address   = {Red Hook, NY, USA},
  url       = {https://papers.neurips.cc/paper/9015-pytorch-an-imperative-style-high-performance-deep-learning-library}
}

@inproceedings{triton,
  title     = {{Triton}: An Intermediate Language and Compiler for Tiled Neural Network Computations},
  author    = {Tillet, Philippe and Kung, Hsiang-Tsung and Cox, David},
  booktitle = {Proceedings of the 3rd ACM SIGPLAN International Workshop on Machine Learning and Programming Languages},
  pages     = {10--19},
  year      = {2019},
  publisher = {ACM},
  address   = {Phoenix, AZ, USA},
  doi       = {10.1145/3315508.3329973},
  url       = {https://doi.org/10.1145/3315508.3329973}
}

@misc{huggingface_tokenizers,
  title        = {{Tokenizers}},
  author       = {{Hugging Face}},
  year         = {2026},
  howpublished = {Online},
  url          = {https://huggingface.co/docs/tokenizers/},
  note         = {Accessed: 2026-06-01}
}

\vspace{-4em}
\begin{IEEEbiography}[{\includegraphics[width=1in,height=1.25in,clip,keepaspectratio]{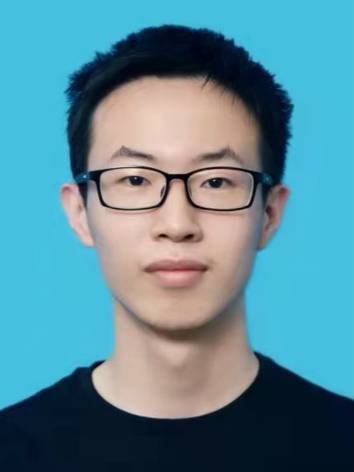}}]{Ziheng Qin}
is currently a Ph.D. candidate with the Department of Computing, The Hong Kong Polytechnic University, under the supervision of Prof. Jiannong Cao.
He received his B.Eng. degree in Computer Science and Technology with first-class honours from Shandong University.
His research interests include agentic system optimization, computer architecture, and system security.
\end{IEEEbiography}
\vspace{-4em}

\begin{IEEEbiography}[{\includegraphics[width=1in,height=1.25in,clip,keepaspectratio]{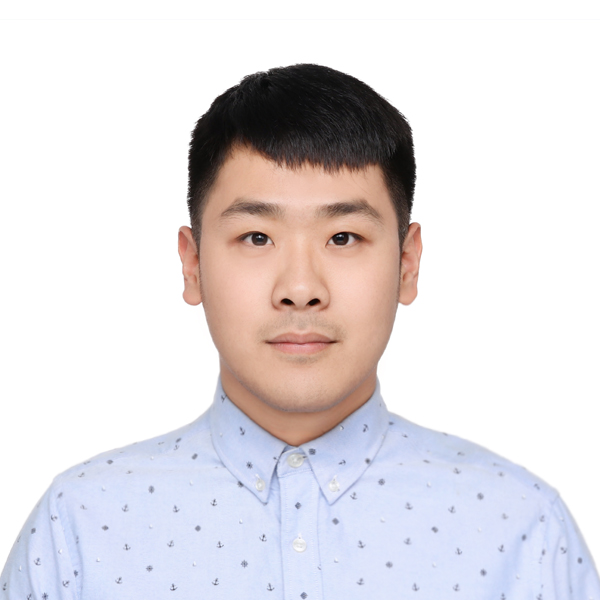}}]{Jiuchen Shi}
(\textit{Member, IEEE}) received his Ph.D. degree under the supervision of Prof. Minyi Guo in the Department of Computer Science and Engineering of Shanghai Jiao Tong University.
He is currently a postdoc research fellow working with Prof. Jiannong Cao in the Department of Computing of The Hong Kong Polytechnic University.
His research interests include resource management, cloud-native computing, and edge artificial intelligence systems.
\end{IEEEbiography}
\vspace{-4em}

\begin{IEEEbiography}[{\includegraphics[width=1in,height=1.25in,clip,keepaspectratio]{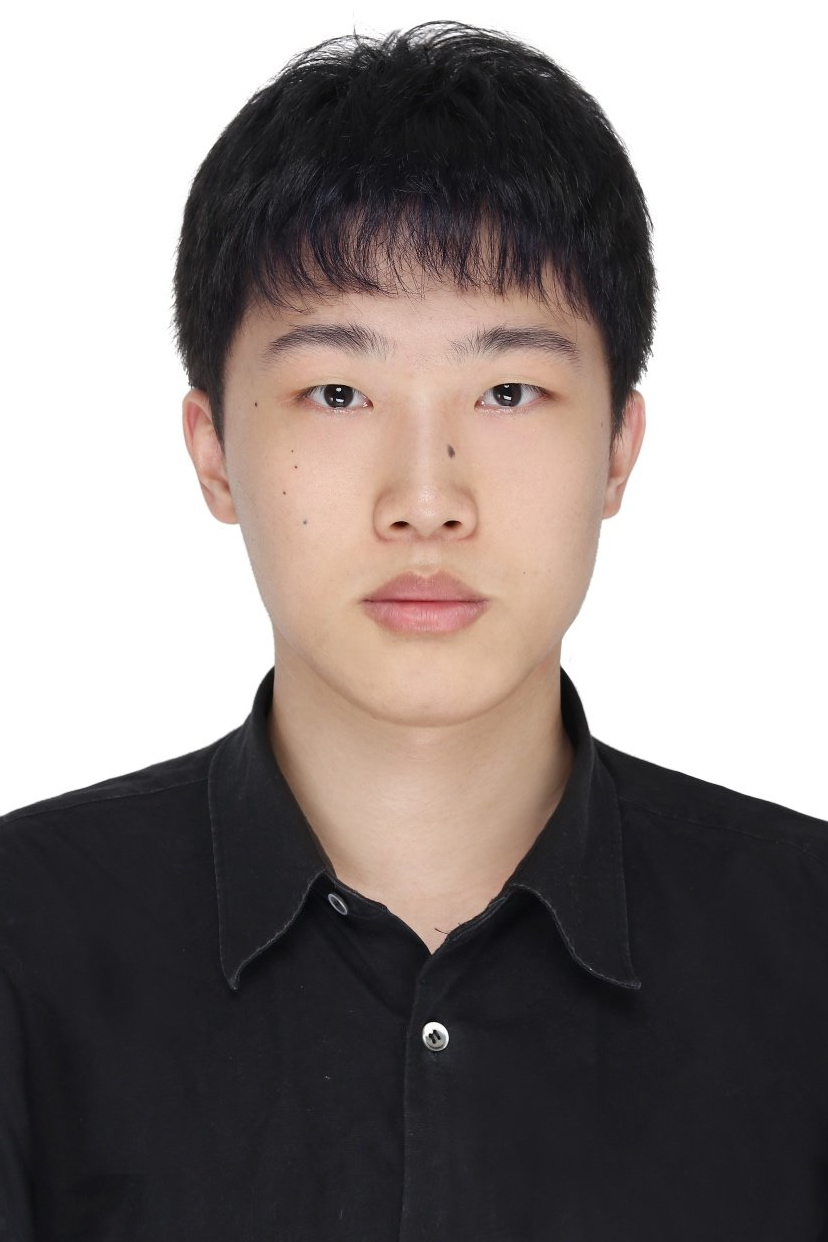}}]{Zhiyuan Hu}
is currently a Ph.D. student with the Department of Computing, The Hong Kong Polytechnic University, Hong Kong, China, under the supervision of Prof. Jiannong Cao.
He received the B.Eng. degree from the South China University of Technology in 2021.
His research interests include edge computing, virtualization, and LLM-based agents.
He is currently a visiting Ph.D. student at the University of Bologna, Italy, under the host supervision of Prof. Paolo Bellavista.
\end{IEEEbiography}
\vspace{-4em}

\begin{IEEEbiography}[{\includegraphics[width=1in,height=1.25in,clip,keepaspectratio]{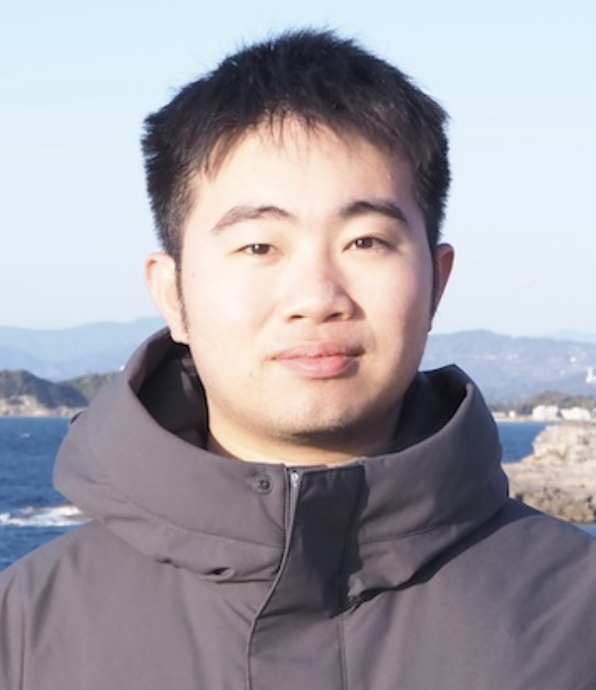}}]{Yuhui Li}
is a Ph.D. candidate at The Hong Kong Polytechnic University.
He received M.Eng. degree from Hunan University in 2024.
Prior to that, he received a B.Eng. degree from Shantou University in 2021.
He has published several high-quality papers in top journals and conferences, including IEEE TC, IEEE TDSC, IEEE INFOCOM, IEEE TITS, IEEE ICME, IEEE TCBB, and IEEE SCC/SSE.
His research interests include network measurements, service computing, and edge computing.
\end{IEEEbiography}
\vspace{-4em}

\begin{IEEEbiography}[{\includegraphics[width=1in,height=1.25in,clip,keepaspectratio]{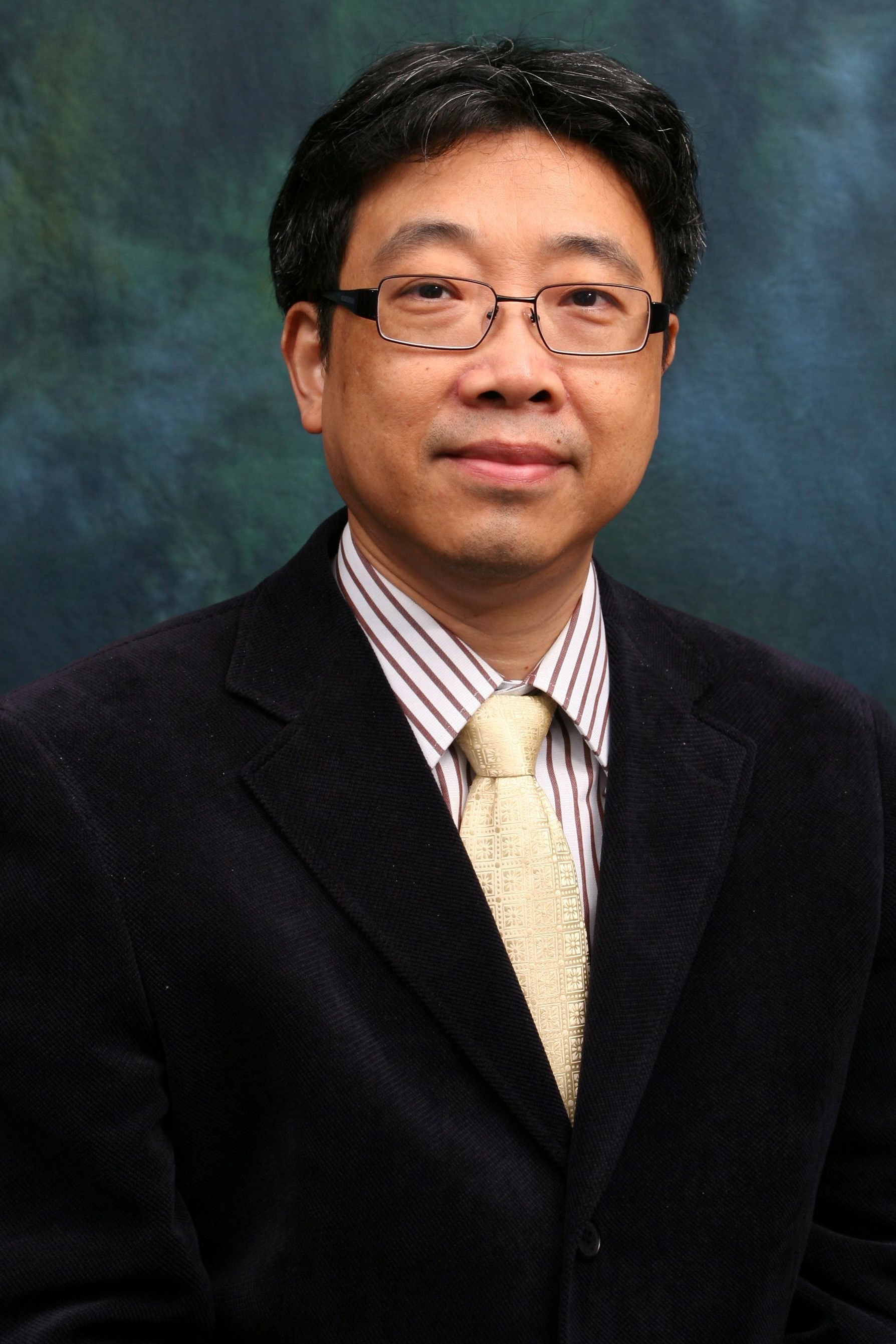}}]{Jiannong Cao}
(\textit{Fellow, IEEE}) is currently the Otto Poon Charitable Foundation Professor in Data Science and the Chair Professor of Distributed and Mobile Computing with the Department of Computing, The Hong Kong Polytechnic University (PolyU), Hong Kong.
He also serves as the Vice President (Education) of PolyU.
He served as the Head of the Department of Computing from 2011 to 2017.
Prof. Cao is a member of Academia Europaea, a Fellow of the IEEE, a Fellow of the China Computer Federation (CCF), and an ACM Distinguished Member.
His research interests include distributed systems and blockchain, wireless sensing and networking, big data and machine learning, and mobile cloud and edge computing.
He has co-authored five books in mobile computing and wireless sensor networks, co-edited nine books, and published over 600 papers in major international journals and conference proceedings.
\end{IEEEbiography}

\end{document}